\documentclass[12pt]{article}
\usepackage[normalem]{ulem}
\usepackage{amsmath}
\usepackage{amssymb}
\usepackage{color}
\begin{document}
\begin{center}
{\large\bf  {Discrete Duality and Continuous Symmetry Transformation Operators: A 3D Massive Field-Theoretic System}}

\vskip 2.0cm

{\sf R. P. Malik$^{(a,b)}$}\\

\vskip 0.1cm
$^{(a)}${\textit {Department of Physics, Institute of Science,\\ Banaras Hindu University,
Varanasi--221005, Uttar Pradesh (U. P.), India}}\\
\vskip 0.1cm

$^{(b)}${\textit{DST Centre for Interdisciplinary Mathematical Sciences,\\
 Institute of Science, Banaras Hindu University, Varanasi--221005, U. P., India}}\\
 \vskip 0.1cm
 
{\small {\sf {e-mails: rpmalik1995@gmail.com; malik@bhu.ac.in}}}

\end{center}

\vskip 1.5cm

\noindent
{\bf Abstract:}
We show the existence of the infinitesimal, continuous and off-shell nilpotent Becchi-Rouet-Stora-Tyutin (BRST) and dual-BRST (i.e. co-BRST)
symmetry transformations for the  BRST-quantized version of a 
three (2 + 1)-dimensional (3D) {\it combined} field-theoretic system of the St{\" u}ckelberg-modified massive 
Abelian 1-form and 2-form gauge theories. The anticommutator of of these nilpotent symmetry operators defines an infinitesimal 
and continuous bosonic symmetry transformation operator. There is existence of the discrete {\it duality} symmetry transformation
operators 
which (i) connect the off-shell nilpotent (co-)BRST symmetry transformation operators, and (ii) enforce the rest masses of the Abelian
1-form and 2-form gauge fields of our theory to be equal. We discuss the infinitesimal and continuous ghost-scale symmetry transformation
operator and obtain the complete algebraic structures that are satisfied by the discrete and continuous symmetry transformation operators
of our theory and establish their connection with the algebra that is satisfied by the cohomological operators of differential geometry.
We briefly comment on the existence of field(s) with the {\it negative} kinetic term(s) in our theory and explain their importance
in the context of cosmology and possible candidate(s) of dark matter.

\vskip 1.0 cm
\noindent
{PACS numbers:   11.15.-q; 11.30.-j; 11.10.Ef}

\vskip 0.8 cm
\noindent
{\it Keywords}: A  3D combined field-theoretic system of the St{\" u}ckelberg-modified massive
Abelian 1-form and 2-form gauge theories; 
(co-)BRST  symmetries; discrete duality symmetries; bosonic and ghost-scale symmetries; algebraic structures; phantom field(s)

\newpage

\section{Introduction}

The rapid theoretical developments in the realm of (super)string theories\footnote{At present, the (super)string theories are the forefront areas of
research activities in theoretical high energy physics (THEP) which are expected to provide (i) a consistent theory of quantum gravity,
(ii) the unification of all the four fundamental interactions of nature (including gravity), (iii) the theoretical aspects of the
standard model of elementary particle physics (SMEPP) as their low energy limit(s), etc. }
(see, e.g., [1-5] and references therein) have required a very high
standard of mathematical sophistication and rigor. As a consequence, {\it this} process of enormous progress has brought 
together a bunch of  active practitioners of THEP and
pure mathematics almost on an equal intellectual footing. In other words, there has been a great deal of confluence and convergence of ideas from 
the research activities in the domains of THEP and pure mathematics (in the modern developments of (super)string theories). Such kinds of overlaps 
of ideas from pure mathematics and THEP have {\it also} been found in the (supersymmetric) quantum field theories which are influenced by the
theoretical developments in 
the realm of (super)string theories. In this context,  mention can be made of the supersymmetric Yang-Mills theories (see, e.g. [6,7]
and references therein), topological field theories (see, e.g. [8-11], higher-spin gauge theories (see, e.g. [12,13] and references therein), etc.
We have devoted quite a number of  years in the study of the higher Abelian $p$-form ($p = 2, 3, ...$) gauge theories within the framework 
of Becchi-Rouet-Stora-Tyutin
(BRST) formalism [14-17] where there has been convergence of ideas from the physical aspects of BRST formalism and mathematical
ingredients that are connected with the de Rham cohomological operators of differential geometry (see, e.g. [18-21]). 
This area of research activity has  {\it also} been inspired by 
the modern developments in (super)string theories because the higher $p$-form ($p = 2, 3...$)
{\it basic} fields\footnote{The SMEPP (that unifies electromagnetic, weak and strong fundamental interactions of nature) 
is one of the most successful theories in THEP where the agreements between {\it its }
theoretical predictions and experiments have 
been outlandish in nature. This theory is  based on the {\it interacting} non-Abelian 1-form (i.e. $p = 1$) Yang-Mills gauge theories where there is 
a well-defined coupling between the gauge fields and the matter fields. The conclusive experimental evidence of the 
rest masses of neutrinos, however,
has given one of the biggest blows to the very foundation(s) of the SMEPP on which it is based.}
appear in the quantum excitations of the (super)strings. We have been able to establish that the St{\" u}ckelberg-modified 
{\it massive} and {\it massless} Abelian $p$-form $(p = 1,2,3)$ gauge theories, in $D = 2 p$ (i.e. $D = 2, 4, 6$)
dimensions of spacetime, are the field-theoretic examples 
for Hodge theory (see, e.g. [22-24] and references therein) within the framework of BRST formalism
where the discrete and continuous symmetries (and corresponding Noether conserved charges) have been able to provide the physical 
realization(s) of the cohomological operators of differential geometry [18-21] at 
the {\it algebraic} level. In addition, we have 
{\it also} devoted time on the study of an {\it odd}  dimensional\footnote{It is worthwhile to mention that we have
also studied the one (0 + 1)-dimensional (1D) toy models as the examples for Hodge theory (see, e.g. [25,26]) within the framework of BRST formalism. However,
these 1D models of Hodge theory are {\it not} the examples of field-theoretic systems. }
(i.e. $ D = 3$) field-theoretic example 
for Hodge theory within the framework of BRST formalism.

In view of the above discussions, we would like to lay emphasis on the following key points.
First of all,  in our earlier work [27] on the 3D BRST-quantized version of the
{\it combined} field-theoretic system of the massless Abelian 1-form and 2-form gauge theories\footnote{The 3D BRST-quantized version of the
combined field-theoretic system has been taken into account because, for the existence of the off-shell nilpotent co-BRST and a bosonic symmetry 
transformation operators in our BRST-quantized theory, it is very much {\it essential} (cf. Secs. 2, 4 and 5 below).}, we have discussed the 
off-shell nilpotent BRST and co-BRST symmetry transformations and a bosonic symmetry transformation together. However, we have {\it not} been able
show the  presence of the
discrete duality symmetry transformations between the Abelian 1-form and 2-form basic  gauge fields. 
Second, in the next research work [28], we have  
discussed the off-shell nilpotent BRST, anti-BRST, co-BRST and anti-co-BRST symmetries and shown the existence of a {\it unique} bosonic symmetry operator
in our 3D BRST-quantized theory (along with the 
infinitesimal ghost-scale symmetry transformation operator). However, once again, we have {\it not} been able to
demonstrate the discrete
duality symmetry transformations that connect (i) the BRST and co-BRST symmetry transformation operators, and (ii) the 
anti-BRST and anti-co-BRST symmetry transformation operators. Third, in the following research paper [29], we have been able to discuss the discrete 
transformation operators between the basic Abelian 1-form and 2-form gauge fields (and the associated  (anti-)ghost fields) of our
3D BRST-quantized version of the above combined field-theoretic system. Finally, in our
last research paper [30] on the above 3D  BRST-quantized field-theoretic system, we have obtained the full set of  
continuous and discrete duality symmetry transformation operators and deduced their algebraic structures. We have been
able to establish the uncanny resemblance  between the algebraic structures obeyed by (i) the de Rham cohomological operators of differential geometry [18-21],
and (ii) the continuous and discrete symmetry transformation operators of our 3D BRST-quantized theory (see, e.g. [30]). 
In all these works [27-30], we have {\it not} devoted 
time on the study of the St{\" u}ckelberg-modified {\it massive} version of the above 3D BRST-quantized 
field-theoretic system.

Against the  backdrop of the above 
set of {\it four} research papers [27-30], it is but natural for us 
to be  motivated to show the existence of (i) the full set of discrete duality symmetry transformation operators
for the non-ghost (i.e. physical) fields
and  the FP-(anti-) ghost fields, (ii) the infinitesimal, continuous and off-shell nilpotent (co-)BRST symmetry transformation operators,
(iii) a bosonic symmetry transformation operator, and (iv) the infinitesimal and continuous ghost-scale symmetry transformation operator,
in the context of the St{\" u}ckelberg-modified {\it massive} version of the above 3D BRST-quantized system.  We also
deduce the algebraic structures among the total discrete and continuous symmetry transformation operators (for the St{\" u}ckelberg-modified
massive version of the  combined field-theoretic system of the Abelian 1-form and 2-form gauge theories
within the framework of BRST formalism) and demonstrate their uncanny resemblance with the algebraic structure of the de Rham
cohomological operators of differential  geometry [18-21] and show that there is one-to-one mapping between (i) the BRST, co-BRST and bosonic
symmetry transformation operators,  and (ii) the cohomological operators. However, this is {\it not} the end of the whole story. In our future endeavor,
we plan to discuss the anti-BRST, anti-co-BRST and a {\it unique} bosonic symmetry transformation operators so that we can obtain
the full algebraic structures of {\it all} the discrete and continuous symmetry transformation operators (of our present 3D BRST-quantized theory)
and establish a two-to-one mapping between the symmetry transformation operators and cohomological operators to prove that the 3D BRST-quantized version of
the St{\" u}ckelberg-modified massive combined field-theoretic system of the Abelian 1-form and 2-form gauge theories is an 
example for Hodge theory.

The theoretical contents of our present investigation are organized as follows. To set up the notation(s), in the next section, we recapitulate the 
bare essentials of our earlier work [29] where we have discussed the infinitesimal, continuous and off-shell nilpotent
(i.e. $s_{(d)b}^2 = 0 $) (co-)BRST symmetry transformations $s_{(d)b}$ for the 3D BRST-quantized version of the Lagrangian density that describes
 the combined field-theoretic  system of the {\it massless} Abelian 1-form and 2-form gauge theories. Our Sec. 3 is devoted to the 
generalization of the above massless 3D field-theoretic system to the  St{\" u}ckelberg-modified {\it massive} version of the
 3D BRST-quantized Abelian 1-form and 2-form gauge theories on the basis of the duality symmetry transformations
where we have been able to show that the Abelian 1-form and 2-form gauge fields must have the {\it same} mass (for the 
validity of the duality symmetry\footnote{It is worthwhile to lay emphasis on the importance (cf. Sec. 8 below) 
of the full duality symmetry transformation
operators [cf. Eq. (14) below] of our 3D BRST-quantized theory which (i) provide the physical realization(s) of the Hodge duality $*$ operator
of differential geometry [18-21] in the well-known mathematical relationship: $\delta = \pm\, *\, d\, * $ between the (co-)exterior derivatives $(\delta)d$
through the relationship $s_d = \pm\, *\, s_b\, * $ [cf. Eq. (21) below] between the (co-)BRST transformation operators $s_{(d)b} $, and 
(ii) the derivation of the non-ghost part of the Lagrangian density [cf. Eq. (12) below] from the knowledge of the most general
forms of the (anti-)BRST and BRST invariant Lagrangian densities, respectively,  for the 3D St{\" u}ckelberg-modified massive 
Abelian 1-form and 2-form gauge theories (cf. Appendices A and B below).}
invariance in  our 3D BRST-quantized theory). The theoretical materials of our Sec. 4
are connected with the discussions on the existence of the infinitesimal, continuous and off-shell 
nilpotent (co-)BRST symmetry transformation operators. In Sec. 5, we derive an infinitesimal and continuous bosonic symmetry transformation operator
that is constructed from the anticommutator of the BRST and co-BRST symmetry transformation operators. Our Sec. 6 contains the 
infinitesimal and continuous version of the ghost-scale symmetry transformation operator and its algebraic structure with the
{\it rest} of the infinitesimal and continuous symmetry transformation operators of our theory. In Sec. 7, we collect {\it together} 
the algebraic structures of {\it all} the continuous and discrete symmetry transformation operators of our 3D BRST-quantized theory.
Finally, in Sec. 8, we summarize our key results and point out the future perspective of our present investigation.

In our Appendices A, B and C, we perform some explicit computations to clarify some of the theoretical statements that have been made in the main
body of our text. To be specific, we have started out with the D-dimensional massive Abelian 1-form and 2-form theories and obtained the local gauge
and corresponding (anti-)BRST symmetry transformations for these theories by exploiting the theoretical strength of the St{\" u}ckelberg-formalism [31].
Finally, we have expressed the most general forms of the (anti-)BRST and BRST invariant Lagrangian densities for {\it these} theories,
respectively, in the specific three
(2 + 1)-dimensional (3D) spacetime. In our Appendix C, we  show that the scalar fields $\phi_{(1, 2)}$ carry the {\it positive} kinetic terms
and the pseudo-scalar fields $\widetilde \phi_{(1, 2)}$ are endowed  the {\it negative} kinetic terms. However, both sets of fields 
(i.e. $\phi_{(1, 2)}$ and $\widetilde \phi_{(1, 2)}$) obey the Klein-Gordon EL-EoM.

{\it Conventions and Notations}: 
Our three $(2 + 1)$-dimensional (3D) flat Minkowskian background
spacetime manifold is characterized by the flat 3D metric tensor $\eta_{\mu\nu} = \text{diag} \,(+1, -1, -1)$ so that the dot product between 
two non-null Lorentz vectors $S_\mu$ and $T_\mu$ is 
defined as: $S \cdot T = \eta_{\mu\nu}\,S^\mu\,T^\nu \equiv S_0 \,T_0 - S_i\, T_i$ where the Greek indices $\mu, \nu, \sigma, ... = 0, 1, 2$ 
stand for the time and space directions and the Latin indices $i, j, k, ... = 1, 2$ denote the space directions {\it only}. 
The 3D totally antisymmetric Levi-Civita tensor $\varepsilon_{\mu\nu\sigma}$ is chosen such that $\varepsilon_{012} = \varepsilon^{012} = +1$ and,
when two of them are contracted in a specific manner,  the standard relationships: $\varepsilon^{\mu\nu\sigma}\,\varepsilon_{\mu\nu\sigma} 
= +\,3!$, $\varepsilon^{\mu\nu\sigma}\,\varepsilon_{\mu\nu\eta} 
= +\,2!\, \delta^\sigma_\eta$,  $\varepsilon^{\mu\nu\sigma}\,\varepsilon_{\mu\eta\kappa} 
= +\,1!\, (\delta^\nu_\eta\, \delta^\sigma_\kappa - \delta^\nu_\kappa\, \delta^\sigma_\eta)$ are satisfied. 
We also adopt the convention of the derivative w.r.t. the antisymmetric tensor field as: $\big (\partial B_{\mu\nu}/ \partial B_{\sigma \kappa}\big ) 
= \frac{1}{2!} \, (\delta^\sigma_\mu\, \delta^\kappa_\nu - \delta^\sigma_\nu\, \delta^\kappa_\mu)$, etc. 
We freely use the 
brackets (...) and [...] in our entire text (in a normal fashion). In some of our equations, the brackets $\{...\}$ and [...] have been used to denote
the anticommutator and commutator, respectively.\\


\section{Preliminaries: Off-Shell Nilpotent (co-)BRST  Symmetries for Massless 3D BRST-Quantized Theory}


The central purpose of our present section is to recapitulate a brief synopsis of our earlier work [29] where we have discussed the off-shell
nilpotent (co-)BRST symmetry transformations for the {\it massless} version of our present St{\" u}ckelberg-modified {\it massive} 
3D BRST-quantized field-theoretic system. In this context.
we begin with the  (co-)BRST invariant Lagrangian density ${\cal L}_{(B)} $ of our earlier work [29] that 
incorporates into  itself  (i) the non-ghost (i.e. physical) part, and (ii) the Faddeev-Popov (FP) 
ghost part, corresponding to the  combined field-theoretic system of the  3D BRST-quantized version of the free 
{\it massless} Abelian 1-form [i.e. $A^{(1)} = A_\mu\, (dx^\mu)$]
and 2-form [i.e. $B^{(2)} = \frac{1}{2!}\, B_{\mu\nu}\, (dx^\mu \wedge dx^\nu)$] gauge theories as follows (see, e.g. [29] for details)
\begin{eqnarray}\label{1}
{\cal L}_{(B)} &=& \dfrac{1}{2}\, {\cal B}^\mu {\cal B}_\mu 
- {\cal B}^\mu \Big(\varepsilon_{\mu\nu\sigma} \partial^\nu A^\sigma - \dfrac{1}{2}\, \partial_\mu \widetilde \phi_2 \Big) 
- B \,(\partial \cdot A) + \dfrac{B^2}{2}  \nonumber\\
&+&{\cal B} \Big(\dfrac{1}{2}\,\varepsilon_{\mu\nu\sigma} \,\partial^\mu B^{\nu\sigma} \Big) - \dfrac{{\cal B}^2} {2} 
+ B^\mu \Big( \partial^\nu B_{\nu\mu} - \dfrac{1}{2}\, \partial_\mu \phi_2 \Big) - \dfrac{1}{2}\, B^\mu B_\mu \nonumber\\
&-& \big(\partial^\mu \bar C^\nu - \partial^\nu \bar C^\mu \big) \big(\partial_\mu C_\nu \big) - \dfrac{1}{2} \Big(\partial  \cdot C - \dfrac{\lambda}{4} \Big) \rho - \dfrac{1}{2} \Big(\partial  \cdot \bar C + \dfrac{\rho}{4} \Big) \lambda \nonumber\\
& -& \dfrac{1}{2} \partial^\mu \bar \beta \, \partial_\mu \beta - \partial^\mu \bar C_1 \, \partial_\mu C_1,
\end{eqnarray} 
where the set of bosonic Nakanishi-Lautrup auxiliary fields ($B,\, {\cal B}, \, B_\mu, \,{\cal B}_\mu $) have been invoked for the linearization 
purposes. For instance, the auxiliary fields ($B,\, {\cal B}$) have been used to linearize (i) the gauge-fixing term for the Abelian 1-form gauge field,
and (ii) the kinetic term for the Abelian 2-form gauge field, respectively. The (pseudo-)scalar fields $(\widetilde \phi_2)\phi_2$ have been
introduced into our theory due to the {\it inherent} reducibility properties of our present 3D field-theoretic system.
It is worthwhile to mention that the FP-ghost terms, corresponding to the free massless Abelian 2-form theory, have been 
systematically derived in our earlier work [23]. In this work,  we
have considered the BRST-quantized version of the 4D St{\"u}ckelberg-modified massive Abelian 2-form 
theory. The limiting case of this massive theory will obviously lead to the derivation of the FP-ghost part for the BRST-quantized version of the 
massless Abelian 2-form gauge theory (which have been taken into account in our  Lagrangian density ${\cal L}_{(B)}$ [cf. Eq. (1)]). We would
like to add that the form of the FP-ghost terms remains unchanged for any arbitrary D-dimensional BRST-quantized version of the St{\"u}ckelberg-modified 
massive Abelian 2-form theory. Hence, for 3D {\it massive} theory, the FP-ghost part for the St{\"u}ckelberg-modified 
massive Abelian 2-form theory is {\it same}.
In the FP-ghost part of the  Lagrangian density (1), the Lorentz vector fermionic 
(i.e. $C_\mu^2 = \bar C_\mu^2 = 0, \, C_\mu \, \bar C_\nu + \bar C_\nu \,  C_\mu = 0, \,C_\mu \, C_\nu + C_\nu \,  C_\mu = 0,$ etc.) 
(anti-)ghost fields $(\bar C_\mu)C_\mu$  carry the ghost numbers $(-1)+1$, respectively, and the bosonic 
(anti-)ghost fields $(\bar \beta)\beta$ are endowed with the ghost numbers $(-2)+2$. The auxiliary (anti-)ghost fields $(\rho)\lambda$ carry
the ghost numbers $(-1)+1$, respectively, because we note that: $\rho = -\, 2\, (\partial \cdot \bar C), \; \lambda =  2\, (\partial \cdot  C) $. 
The FP-ghost term (i.e. $- \,\partial^\mu \bar C_1 \, \partial_\mu C_1 $) for the massless free Abelian 1-form 
theory is the standard book material where the Lorentz scalar (anti-)ghost fields $(\bar C_1)C_1$ are fermionic 
(i.e. $C_1^2 = \bar C_1^2 = 0, \; C_1\, \bar C_1 + \bar C_1 \, C_1 = 0$) in nature.
These (anti-)ghost fields are required (in our BRST-quantized theory) to maintain the sacrosanct 
property of {\it unitarity} at any arbitrary order of perturbative computations for any given physical process (that is allowed by the 
properly D-dimensional BRST-quantized theory of any variety).

It is straightforward to check that the following infinitesimal, continuous and off-shell nilpotent (i.e. $s_{(d)b}^2 = 0$) 
(co-)BRST transformations $s_{(d)b}$, namely;
\begin{eqnarray}\label{2}
&& s_d \,B_{\mu \nu} = \varepsilon_{\mu\nu\sigma}\, \partial^\sigma \bar C_1, \qquad \quad
s_d \,A_\mu = - \varepsilon_{\mu\nu\sigma}\,\partial^\nu \bar C^\sigma, \quad \qquad s_d \,\bar C_\mu  = -\, \partial_\mu \bar \beta,  \nonumber\\
&& s_d \, C_\mu  = - \,{\cal B}_\mu,  \qquad\quad 
 s_d \, C_1 =  {\cal B}, \qquad \quad
s_d \,\beta = - \,\lambda,  \qquad \quad
s_d \,\widetilde \phi_2  = \rho, \nonumber\\
&& s_d \,\big[\rho,  \,\lambda , \phi_2, \bar \beta,\,  \, B,\, {\cal B}, \, (\partial \cdot A), \,\bar C_1, \,B_\mu, \, {\cal B}_\mu,
(\partial^\nu B_{\nu\mu})  \big] = 0,  
\end{eqnarray} 
\begin{eqnarray}\label{3}
&& s_b \, B_{\mu \nu} = - \big(\partial_\mu C_\nu - \partial_\nu C_\mu\big),  \qquad \quad s_b\, A_\mu = \partial_\mu C_1, \qquad  
\quad s_b \,C_\mu  = -\, \partial_\mu \beta,  \nonumber\\ && s_b \,\bar C_\mu  = B_\mu, \qquad \quad 
 s_b \,\bar C_1 = B, \qquad \quad 
s_b \,\bar \beta = -\, \rho, \qquad \quad  s_b \phi_2  = \lambda, \nonumber\\
&& s_b \,\big[ \rho, \, \lambda, \, B,\, {\cal B}, \widetilde \phi_2, \beta,\, C_1,\, \, B_\mu,\, {\cal B}_\mu, \,
(\varepsilon_{\mu\nu\sigma} \, \partial^\nu A^\sigma), \, (\varepsilon_{\mu\nu\sigma} \, \partial^\mu B^{\nu\sigma})  \big] = 0, 
\end{eqnarray} 
are the {\it symmetry} transformations 
for the action integral: $S = \int d^3 x\, {\cal L}_{(B)}$ because the Lagrangian density ${\cal L}_{(B)} $ 
[cf. Eq. (1)] transforms to the
total spacetime derivatives under the above nilpotent (co-)BRST [i.e. (dual-)BRST]  transformations as follows:
\begin{eqnarray}\label{4}
s_d {\cal L}_{(B)} = - \partial_\mu\Big[ \big(\partial^\mu \bar C^\nu - \partial^\nu \bar C^\mu \big)\, {\cal B}_\nu 
- {\cal B} \, \partial^\mu \bar C_1 - \frac{1}{2}\, \rho\, {\cal B}^\mu - \frac{1}{2}\, \lambda\, \partial^\mu \bar \beta \Big],
\nonumber\\
s_b \, {\cal L}_{(B)} = -\partial_\mu \Big[ \big(\partial^\mu C^\nu - \partial^\nu C^\mu \big)\, B_\nu + B \, \partial ^\mu C_1 
+ \frac{1}{2}\,\lambda\, B^\mu - \dfrac{1}{2}\,\rho\, \partial^\mu \beta  \Big].
\end{eqnarray} 
In addition to the above  off-shell nilpotent (co-)BRST  symmetry transformations [cf. Eqs. (2),(3)], the Lagrangian density ${\cal L}_{(B)} $
respects a set of discrete {\it duality} symmetry transformations in the 
non-ghost and ghost sectors. These transformations are:
\begin{eqnarray}\label{5}
&& A_\mu \longrightarrow \,\mp\; \dfrac{i}{2}\, \varepsilon_{\mu\nu\sigma}\, B^{\nu\sigma},  \quad 
B_{\mu\nu} \longrightarrow \,\pm \; i\,\varepsilon_{\mu\nu\sigma}\, A^\sigma, \quad 
B \longrightarrow \, \mp\; i\, {\cal B}, \qquad {\cal B} \longrightarrow \,\pm\, i\, B,\nonumber\\
&&B_\mu \longrightarrow \,\mp\; i \;{\cal B}_\mu, \qquad 
{\cal B}_\mu \longrightarrow\, \; \pm\; i\; B_\mu,  \qquad \;  
 \phi_2 \longrightarrow \, \mp\; i\, \widetilde \phi_2, \qquad \;
\widetilde \phi_2 \longrightarrow \,\pm\; i \,\phi_2.
\end{eqnarray}
\begin{eqnarray}\label{6}
&&C_\mu \,\longrightarrow\, \pm\; i\,\bar C_\mu, \qquad \quad  \bar C_\mu \,\longrightarrow\, \pm\; i\, C_\mu, \qquad \quad 
C_1 \,\longrightarrow\, \mp\;i\,\bar C_1,  \nonumber\\
&&\bar C_1 \,\longrightarrow\, \mp\; i\, C_1, \qquad \quad 
\beta \,\longrightarrow\, \pm\; i\,\bar \beta, \qquad \quad  \quad \bar \beta \,\longrightarrow\, \mp\;i\,\beta, \nonumber\\
&&\rho \,\longrightarrow\, \mp\; i\,\lambda, ~\qquad\quad \quad \lambda \,\longrightarrow\, \mp\;i\,\rho. 
\end{eqnarray} 
Thus, it is clear that the total (co-)BRST invariant Lagrangian density (1) respects the discrete duality symmetry 
transformations (see, e.g. [29]) which turns out to be the sum of the discrete transformations 
that have been listed in equations (5) and (6).

We end this section with a few  crucial remarks. 
The discrete symmetry transformations are called as the {\it duality} symmetry transformations because the basic 1-form 
and 2-form fields are connected with each-other [cf. Eq. (5)] and they are {\it dual} to each-other on a flat 3D 
Minkowskian spacetime manifold (due to the operation of the Hodge duality operator). In addition to the above remark, we note that 
the total kinetic terms (owing their origin to the exterior derivative of differential geometry)
for the Abelian 1-form and 2-form gauge fields remain invariant under the 
infinitesimal, continuous and off-shell nilpotent BRST transformations. On
the other hand, it is the total gauge-fixing terms (for the Abelian 1-from and 2-form gauge fields) that remain unchanged under the 
infinitesimal, continuous and off-shell nilpotent
co-BRST transformations. These gauge-fixing terms (see, e.g. [29])
owe their origin to the co-exterior derivative of differential geometry [18-21]. In addition, we note that, for the 
existence of the co-BRST symmetry transportations [cf. Eq. (2)], it is
essential to consider the BRST-quantized combined  field-theoretic system of the massless 
Abelian 1-form and 2-form gauge theories {\it together}  because it can be checked that the variations of (i) the kinetic
term for the Abelian 2-form theory, and (ii) the FP-ghost part of the Abelian 1-form theory, add-up together to produce a total
spacetime derivative term (i.e. $+\,\partial_\mu [{\cal B} \, \partial^\mu \bar C_1]$) which is present in 
the square bracket on the r.h.s. of equation (4).\\



\section{ Discrete Duality Symmetries: Lagrangian Density for  Modified Massive 3D BRST-Quantized Theory}


Taking into account our discussions in Appendices A and B, first of all, we generalize the non-ghost part of the {\it massless} 3D
BRST-quantized version of the Lagrangian density ${\cal L}_{(B)}$ [cf. Eq. (1)] to its counterpart non-ghost part of the Lagrangian density
(i.e. ${\cal L}^{(NG)}_{(B, {\cal B})}$) for
the  3D St{\" u}ckelberg-modified {\it massive} combined
field-theoretic system of the Abelian 1-form and 2-form gauge theories as  follows
\begin{eqnarray}\label{7}
&&{\cal L}^{(NG)}_{(B, {\cal B})} = \dfrac{1}{2}\, {\cal B}^\mu {\cal B}_\mu 
- {\cal B}^\mu \Big(\varepsilon_{\mu\nu\sigma} \partial^\nu A^\sigma - \dfrac{1}{2}\, \partial_\mu \widetilde \phi_2  + m_1\, 
\widetilde \phi_\mu \Big) - B \,\Big [(\partial \cdot A) + m_1\, \phi_1 \Big]  + \dfrac{B^2}{2}  \nonumber\\
&+&{\cal B} \Big(\dfrac{1}{2}\,\varepsilon^{\mu\nu\sigma} \,\partial_\mu B_{\nu\sigma} + m_2\, \widetilde \phi_1 \Big) - \dfrac{{\cal B}^2} {2} 
+ B^\mu \Big( \partial^\nu B_{\nu\mu} - \dfrac{1}{2}\, \partial_\mu \phi_2 + m_2\, \phi_\mu \Big) - \dfrac{1}{2}\, B^\mu B_\mu 
- \dfrac{1}{2}\,{\cal B}_1^2 \nonumber\\
&-& {\cal B}_1\, \Big [ (\partial \cdot \widetilde \phi) + \dfrac{m_1}{2}\, \widetilde \phi_2 \Big ] 
+ \dfrac{1}{2}\,{B}_1^2 + {B}_1\, \Big [ (\partial \cdot \phi) + \dfrac{m_2}{2}\, \phi_2 \Big ] - \dfrac{m_2^2}{4} \, B_{\mu\nu} \, B^{\mu\nu} 
+  \dfrac{m_1^2}{2} \, A_{\mu} \, A^{\mu} \nonumber\\
&-& m_1\, A_\mu \, \partial^\mu \phi_1 - \dfrac{m_2}{2} \, \big (\varepsilon^{\mu\nu\sigma} \,
\partial_\mu B_{\nu\sigma} \big )\, \widetilde \phi_1 + \dfrac{1}{2}\, \partial_\mu \phi_1 \; \partial^\mu \phi_1 -  \dfrac{1}{2}\, 
\partial_\mu \widetilde \phi_1 \;  \partial^\mu \widetilde \phi_1 + \dfrac{m_2}{2} \, B_{\mu\nu} \, \Phi^{\mu\nu} \nonumber\\
&+& \dfrac{m_1}{2} \, \varepsilon^{\mu\nu\sigma} \, A_\mu \,\widetilde \Phi_{\nu\sigma} - \dfrac{1}{4}\,\Phi^{\mu\nu}\, \Phi^{\mu\nu}
+ \dfrac{1}{4}\,\widetilde \Phi^{\mu\nu}\, \widetilde \Phi^{\mu\nu},
\end{eqnarray}
which respects, in addition to the discrete duality symmetry transformations (5), the following discrete duality symmetry transformations, namely;
 \begin{eqnarray}\label{8}
&&\phi_\mu \longrightarrow \, \mp\; i\, \widetilde \phi_\mu, \quad 
\widetilde \phi_\mu \longrightarrow \,\pm\; i \,\phi_\mu, \quad \Phi_{\mu\nu} \longrightarrow \, \mp\; i\, \widetilde \Phi_{\mu\nu}, \quad 
\widetilde \Phi_{\mu\nu} \longrightarrow \,\pm\; i \,\Phi_{\mu\nu}, \quad m_1 \longleftrightarrow m_2, \nonumber\\
&& B_1 \longrightarrow \, \mp\; i\, {\cal B}_1, \quad {\cal B}_1 \longrightarrow \, \pm\; i\, B_1,
\quad  \phi_{(1, 2)} \longrightarrow \, \mp\; i\, \widetilde \phi_{(1, 2)}, \qquad \;
\widetilde \phi_{(1, 2)} \longrightarrow \,\pm\; i \,\phi_{(1, 2)},
\end{eqnarray}
modulo some total spacetime derivatives. To be precise, we obtain the following relationships between a couple of terms, taken at a time,
from the Lagrangian density 
$ {\cal L}^{(NG)}_{(B, {\cal B})}$
due to the above discrete duality symmetry transformations [cf. Eqs. (5),(8)], namely;
\begin{eqnarray}\label{9}
&& \dfrac{1}{2}\, \partial_\mu \phi_1\, \partial^\mu \phi_1 \longleftrightarrow -\, \dfrac{1}{2}\, \partial_\mu 
\widetilde \phi_1\, \partial^\mu \widetilde \phi_1, \quad
-\,\dfrac{1}{4}\, \Phi^{\mu\nu}\, \Phi_{\mu\nu} \longleftrightarrow +\,\dfrac{1}{4}\, \widetilde \Phi^{\mu\nu}\, \widetilde \Phi_{\mu\nu}, \quad
\dfrac{1}{2}\, B^2_1 \longleftrightarrow - \, \dfrac{1}{2}\, {\cal B}^2_1,\nonumber\\ 
&&\dfrac{m_1^2}{2}\, A_\mu \, A^\mu  \longleftrightarrow -\, \dfrac{m_2^2}{4}\,B_{\mu\nu}\, B^{\mu\nu},
  \quad \dfrac{1}{2}\, B^2 \longleftrightarrow - \, \dfrac{1}{2}\, {\cal B}^2, \quad 
\dfrac{1}{2}\, {\cal B}^\mu \, {\cal B}_\mu \longleftrightarrow - \, \dfrac{1}{2}\, B^\mu \, B_\mu, \nonumber\\
&& \dfrac{m_2}{2} \, B_{\mu\nu} \, \Phi^{\mu\nu} \longleftrightarrow \dfrac{m_1}{2} \, \varepsilon^{\mu\nu\sigma} \, A_\mu \,\widetilde \Phi_{\nu\sigma},
\quad - m_1\, A_\mu \, \partial^\mu \phi_1 \longleftrightarrow  - \dfrac{m_2}{2} \; \varepsilon^{\mu\nu\sigma} \,
\big (\partial_\mu B_{\nu\sigma} \big )\, \widetilde \phi_1, \nonumber\\
&& - B \,\Big [(\partial \cdot A) + m_1\, \phi_1 \Big] \longleftrightarrow 
{\cal B} \Big(\dfrac{1}{2}\,\varepsilon^{\mu\nu\sigma} \,\partial_\mu B_{\nu\sigma} + m_2\, \widetilde \phi_1 \Big), \nonumber\\
&&{B}_1\, \Big [ (\partial \cdot \phi) + \dfrac{m_2}{2}\, \phi_2 \Big ] \longleftrightarrow 
- {\cal B}_1\, \Big [ (\partial \cdot \widetilde \phi) + \dfrac{m_1}{2}\, \widetilde \phi_2 \Big ], \nonumber\\
&&- \,{\cal B}^\mu \Big(\varepsilon_{\mu\nu\sigma} \partial^\nu A^\sigma - \dfrac{1}{2}\, \partial_\mu \widetilde \phi_2  + m_1\, 
\widetilde \phi_\mu \Big) \longleftrightarrow 
+ \,B^\mu \Big( \partial^\nu B_{\nu\mu} - \dfrac{1}{2}\, \partial_\mu \phi_2 + m_2\, \phi_\mu \Big),
\end{eqnarray}
which establish that the {\it total} non-ghost part of the Lagrangian density $ {\cal L}^{(NG)}_{(B, {\cal B})}$ remains {\it invariant} under
the above discrete duality symmetry transformations that have been listed in equations (5) and (8). The key observations, at this stage of our
discussions, are (i) the 3D Abelian 1-form and 2-form basic gauge fields, (ii) the (pseudo-)scalar fields $(\widetilde \phi_{(1, 2)})\phi_{(1, 2)}$, 
(iii) the gauge-fixing term for the 3D free Abelian 1-form gauge field and kinetic term for the Abelian 2-form gauge field, and (iv) 
the gauge-fixing term for the 3D free Abelian 2-form gauge field and kinetic term for the Abelian 1-form gauge field, etc., are {\it dual} to each-other. 
The other key observations
are the kinetic terms for (i) the (pseudo-)scalar fields $(\widetilde \phi_{(1, 2)})\phi_{(1, 2)}$, and (ii) the St{\" u}ckelberg vector field $\phi_\mu$ 
(corresponding to the massive Abelian 2-form field) and
the axial-vector field $\widetilde \phi_\mu$
(that has been introduced in the kinetic term for the Abelian 1-form massive gauge field
due to its reducibility property), have relative sign {\it difference}. We comment on these observations in our Sec. 8 (see below).

Against the backdrop of the above discussions, it is interesting to point out that we have the 
following expression for the FP-ghost part (i.e. ${\cal L}^{(FP)}_{(B, {\cal B})}$) of the 3D BRST-quantized 
version  of the  St{\" u}ckelberg-modified massive combined
field-theoretic system of the Abelian 2-form and 1-form gauge theories as follows (cf. Appendices A and B)
\begin{eqnarray}\label{10}
&&{\cal L}^{(FP)}_{(B, {\cal B})} = 
  \big(\partial_\mu \bar C_2 - m_2\, \bar C_\mu \big) \big(\partial^\mu C_2 - m_2\, C^\mu \big) + \frac{1}{2}\, m_2^2\; \bar \beta \,\beta 
 - \frac{1}{2}\,\partial_\mu \bar \beta \,\partial^\mu \beta 
\nonumber\\
&-& \big(\partial_\mu \bar C_\nu - \partial_\nu \bar C_\mu \big) \big(\partial^\mu C^\nu \big) 
 - \frac{1}{2}\,\Big [(\partial \cdot \bar C) +  m_2 \, \bar C_2 + \frac{\rho}{4} \Big] \, \lambda \nonumber\\  
&-& \frac{1}{2}\, \Big [(\partial \cdot C) +  m_2 \, C_2 - \frac{\lambda}{4} \Big ]\, \rho 
- \partial_\mu \bar C_1 \, \partial^\mu C_1 + m_1^2 \, \bar C_1\, C_1,
\end{eqnarray} 
which respects the following discrete duality symmetry transformations
\begin{eqnarray}\label{11}
&&C_\mu \,\longrightarrow\, \pm\; i\,\bar C_\mu, \qquad \quad  \bar C_\mu \,\longrightarrow\, \pm\; i\, C_\mu, \qquad \quad 
C_1 \,\longrightarrow\, \mp\;i\,\bar C_1,  \nonumber\\
&&\bar C_1 \,\longrightarrow\, \mp\; i\, C_1, \qquad \quad \quad
\beta \,\longrightarrow\, \pm\; i\,\bar \beta, \qquad \quad \quad \bar \beta \,\longrightarrow\, \mp\;i\,\beta, \nonumber\\
&&\rho \,\longrightarrow\, \mp\; i\,\lambda, ~\quad \lambda \,\longrightarrow\, \mp\;i\,\rho, \quad 
C_2 \,\longrightarrow\, \pm\;i\,\bar C_2,  \quad
\bar C_2 \,\longrightarrow\, \pm\; i\, C_2,
\end{eqnarray} 
provided we do {\it not} take into account the discrete symmetry transformation: $m_1 \leftrightarrow m_2 $ that exists in the non-ghost sector
of our 3D BRST-quantized version of the {\it combined} field-theoretic system of the St{\"u}ckelberg-modified massive Abelian 1-form and 2-form
gauge theories [cf. Eq. (8)]. To be more precise, all the individual terms of the FP-ghost part (i.e. ${\cal L}^{(FP)}_{(B, {\cal B})}$) of the
Lagrangian density remain {\it self} invariant  except the exchange transformation: 
$\frac{1}{2}\,[(\partial \cdot C) +  m_2 \, C_2 - \frac{\lambda}{4} ]\, \rho \Longleftrightarrow 
\frac{1}{2}\, [(\partial \cdot \bar C) +  m_2 \, \bar C_2 + \frac{\rho}{4}] \, \lambda $ when we do {\it not} take into consideration the
discrete transformation:  $m_1 \leftrightarrow m_2 $. We explain, in the next paragraph,  the reason behind the non-existence of the duality symmetry
transformation:  $m_1 \leftrightarrow m_2 $ in the ghost-sector [cf. Eq. (10)] of our 3D BRST-quantized combined field-theoretic system.

It is worthwhile to point out that, right from the beginning, 
we observe that the non-ghost, and  ghost-parts of the {\it total}
(co-)BRST invariant  Lagrangian density: $ {\cal L}_{(B, {\cal B})} = {\cal L}^{(NG)}_{(B, {\cal B})} +  {\cal L}^{(FP)}_{(B, {\cal B})}$
are decoupled. Moreover, we observe that, in the non-ghost part of the the Lagrangian density $ {\cal L}^{(NG)}_{(B, {\cal B})}$,
there is a {\it duality} between the Abelian 1-form and 2-form gauge fields [cf. Eq. (5)]. This is the reason that we have
the existence of the discrete symmetry transformation: $m_1 \leftrightarrow m_2 $ in the non-ghost sector of our 3D BRST-quantized
theory. There is {\it no} 
existence of such kind of discrete symmetry in the ghost-sector because the (anti-)ghost fields corresponding to the Abelian 1-form and 2-from gauge
fields are {\it decoupled} [cf. Eq. (10)]. In other words, the (anti-)ghost fields 
(i.e. $\bar C_\mu, \,C_\mu, \, \bar \beta, \, \beta, \bar C_2, \, C_2 $)  
corresponding to Abelian 2-form field $B_{\mu\nu}$ have {\it no} relationship with
the (anti-)ghost fields (i.e. $\bar C_1, \; C_1 $) that are related to the Abelian 1-form field $A_\mu$. Thus, there is {\it no} analogue 
of equation (5) in the FP-ghost part of the {\it total} Lagrangian density. This is the key reason that we do {\it not} have 
the discrete duality symmetry transformation: $m_1 \leftrightarrow m_2 $ in the ghost sector. Thus, as far as the 
existence of the discrete {\it duality} symmetry transformation for the  {\it total} (co-)BRST invariant Lagrangian 
density: $ {\cal L}_{(B, {\cal B})} = {\cal L}^{(NG)}_{(B, {\cal B})} +  {\cal L}^{(FP)}_{(B, {\cal B})}$ is concerned, we are compelled
to take the condition: $m_1 = m_2 = m$ on the rest masses of our 3D BRST-quantized theory (where the massive Abelian 1-form and 2-form gauge
fields are present {\it together} with their respective rest masses which are set to be {\it equal} on symmetry grounds).

In view of the above thorough discussions, we have the {\it final} expression for the {\it total} (co-)BRST invariant Lagrangian 
density: $ {\cal L}_{(B, {\cal B})} = {\cal L}^{(NG)}_{(B, {\cal B})} +  {\cal L}^{(FP)}_{(B, {\cal B})}$. To avoid a very lengthy expression
for the BRST-quantized version of  Lagrangian 
density (i.e. $ {\cal L}_{(B, {\cal B})}$), we express the non-ghost part (i.e. ${\cal L}^{(NG)}_{(B, {\cal B})} $) and the
FP-ghost part (i.e. ${\cal L}^{(FP)}_{(B, {\cal B})} $) of our  Lagrangian 
densities, separately and independently, as follows
\begin{eqnarray}\label{12}
&&{\cal L}^{(NG)}_{(B, {\cal B})} = \dfrac{1}{2}\, {\cal B}^\mu {\cal B}_\mu 
- {\cal B}^\mu \Big(\varepsilon_{\mu\nu\sigma} \partial^\nu A^\sigma - \dfrac{1}{2}\, \partial_\mu \widetilde \phi_2  + m\, 
\widetilde \phi_\mu \Big) - B \,\Big [(\partial \cdot A) + m\, \phi_1 \Big]  + \dfrac{B^2}{2}  \nonumber\\
&+&{\cal B} \Big(\dfrac{1}{2}\,\varepsilon^{\mu\nu\sigma} \,\partial_\mu B_{\nu\sigma} + m\, \widetilde \phi_1 \Big) - \dfrac{{\cal B}^2} {2} 
+ B^\mu \Big( \partial^\nu B_{\nu\mu} - \dfrac{1}{2}\, \partial_\mu \phi_2 + m\, \phi_\mu \Big) - \dfrac{1}{2}\, B^\mu B_\mu 
- \dfrac{1}{2}\,{\cal B}_1^2 \nonumber\\
&-& {\cal B}_1\, \Big [ (\partial \cdot \widetilde \phi) + \dfrac{m}{2}\, \widetilde \phi_2 \Big ] 
+ \dfrac{1}{2}\,{B}_1^2 + {B}_1\, \Big [ (\partial \cdot \phi) + \dfrac{m}{2}\, \phi_2 \Big ] - \dfrac{m^2}{4} \, B_{\mu\nu} \, B^{\mu\nu} 
+  \dfrac{m^2}{2} \, A_{\mu} \, A^{\mu} \nonumber\\
&-& m\, A_\mu \, \partial^\mu \phi_1 - \dfrac{m}{2}\, \big (\varepsilon^{\mu\nu\sigma} \,
\partial_\mu B_{\nu\sigma} \big )\, \widetilde \phi_1 + \dfrac{1}{2}\, \partial_\mu \phi_1 \; \partial^\mu \phi_1 -  \dfrac{1}{2}\, 
\partial_\mu \widetilde \phi_1 \;  \partial^\mu \widetilde \phi_1 + \dfrac{m}{2} \, B_{\mu\nu} \, \Phi^{\mu\nu} \nonumber\\
&+& \dfrac{m}{2} \, \varepsilon^{\mu\nu\sigma} \, A_\mu \,\widetilde \Phi_{\nu\sigma} - \dfrac{1}{4}\,\Phi^{\mu\nu}\, \Phi^{\mu\nu}
+ \dfrac{1}{4}\,\widetilde \Phi^{\mu\nu}\, \widetilde \Phi^{\mu\nu},
\end{eqnarray}
\begin{eqnarray}\label{13}
&&{\cal L}^{(FP)}_{(B, {\cal B})} = 
  \big(\partial_\mu \bar C_2 - m\, \bar C_\mu \big) \big(\partial^\mu C_2 - m\, C^\mu \big) + \frac{1}{2}\, m^2\; \bar \beta \,\beta 
 - \frac{1}{2}\,\partial_\mu \bar \beta \,\partial^\mu \beta 
\nonumber\\
&-& \big(\partial_\mu \bar C_\nu - \partial_\nu \bar C_\mu \big) \big(\partial^\mu C^\nu \big) 
 - \frac{1}{2}\,\Big [(\partial \cdot \bar C) +  m \, \bar C_2 + \frac{\rho}{4} \Big] \, \lambda \nonumber\\  
&-& \frac{1}{2}\Big [(\partial \cdot C) +  m \, C_2 - \frac{\lambda}{4} \Big ]\, \rho 
- \partial_\mu \bar C_1 \, \partial^\mu C_1 + m^2 \, \bar C_1\, C_1,
\end{eqnarray} 
where, as is obvious, the non-ghost part of the Lagrangian density is represented by ${\cal L}^{(NG)}_{(B, {\cal B})}$ and the
FP-ghost part is described by ${\cal L}^{(FP)}_{(B, {\cal B})}$. Under the following 
{\it combined} discrete duality symmetry transformations in the non-ghost and ghost sectors, namely;
\begin{eqnarray}\label{14}
&& A_\mu \longrightarrow \,\mp\; \frac{i}{2}\, \varepsilon_{\mu\nu\sigma}\, B^{\nu\sigma},  \;\;
B_{\mu\nu} \longrightarrow \,\pm \; i\,\varepsilon_{\mu\nu\sigma}\, A^\sigma, \quad
B \longrightarrow \, \mp\; i\, {\cal B},  \quad {\cal B} \longrightarrow \,\pm\, i\, B,\nonumber\\
&&B_\mu \longrightarrow \,\mp\; i \;{\cal B}_\mu, \qquad 
{\cal B}_\mu \longrightarrow\, \; \pm\; i\; B_\mu,  \qquad \Phi_{\mu\nu} \longrightarrow \, \mp\; i\, \widetilde \Phi_{\mu\nu}, \qquad 
\widetilde \Phi_{\mu\nu} \longrightarrow \,\pm\; i \,\Phi_{\mu\nu}, 
 \nonumber\\
&&\phi_\mu \longrightarrow \, \mp\; i\, \widetilde \phi_\mu, \qquad 
\widetilde \phi_\mu \longrightarrow \,\pm\; i \,\phi_\mu, \, \qquad 
\phi_{(1, 2)} \longrightarrow  \mp\; i\, \widetilde \phi_{(1, 2)}, \qquad 
\widetilde \phi_{(1, 2)} \longrightarrow \,\pm\; i \,\phi_{(1, 2)}, \nonumber\\
&& B_1 \longrightarrow \, \mp\; i\, {\cal B}_1, \qquad {\cal B}_1 \longrightarrow \, \pm\; i\, B_1, \qquad
C_\mu \,\longrightarrow\, \pm\; i\,\bar C_\mu, \qquad \quad  \bar C_\mu \,\longrightarrow\, \pm\; i\, C_\mu, \nonumber\\ 
&& C_1 \,\longrightarrow\, \mp\;i\,\bar C_1,  \qquad
\bar C_1 \,\longrightarrow\, \mp\; i\, C_1, \qquad
\beta \,\longrightarrow\, \pm\; i\,\bar \beta, \qquad \quad \quad \bar \beta \,\longrightarrow\, \mp\;i\,\beta, \nonumber\\
&&\rho \,\longrightarrow\, \mp\; i\,\lambda, ~\qquad \quad \lambda \,\longrightarrow\, \mp\;i\,\rho, \qquad \quad
C_2 \,\longrightarrow\, \mp\;i\,\bar C_2,  \qquad \quad
\bar C_2 \,\longrightarrow\, \mp\; i\, C_2,
\end{eqnarray}
the total (co-)BRST invariant Lagrangian density  $ {\cal L}_{(B, {\cal B})}$ remains {\it invariant}
[where we have taken into account the rest masses of the Abelian 1-form and 2-form gauge fields to be the same 
(i.e. $m_1 = m_2 = m$) for our BRST-quantized 3D field-theoretic system].

To sum up,  we have {\it already} (i) provided the reason behind the
non-existence of the discrete symmetry transformation: $m_1 \leftrightarrow m_2 $ in the FP-ghost sector, and (ii) 
argued that the equality of the rest masses (i.e.  $m_1 = m_2 = m$) is required for the validity of the discrete
duality symmetry transformations (14) in our theory. In addition to {\it this} discrete symmetry transformations (that have been listed in the above
equation), we also have infinitesimal and continuous {\it fermionic} as well as {\it bosonic}
symmetry transformations  in in our theory which we discuss in the sections
that follow henceforth.\\



\section{Off-Shell Nilpotent (co-)BRST Symmetries: Modified Massive 3D BRST-Quantized Theory}


To corroborate our  repeated
claim for the (co-)BRST invariance of the Lagrangian density  $ {\cal L}_{(B, {\cal B})} = {\cal L}^{(NG)}_{(B, {\cal B})}  + {\cal L}^{(FP)}_{(B, {\cal B})}
$ [cf. Eqs. (12),(13)] in the pervsious section, we note that, under the following
infinitesimal, continuous and off-shell nilpotent (co-)BRST transformations
\begin{eqnarray} \label{15}
&& s_d \,B_{\mu \nu} = \varepsilon_{\mu\nu\sigma}\, \partial^\sigma \bar C_1, \quad
s_d \,A_\mu = - \,\varepsilon_{\mu\nu\sigma}\,\partial^\nu \bar C^\sigma, \quad s_d \,\bar C_\mu  = -\, \partial_\mu \bar \beta, \quad
 s_d \,\widetilde \phi_1 = m\, \bar C_1, \nonumber\\
&& s_d \, C_\mu  = - \,{\cal B}_\mu,  \qquad 
 s_d \, C_1 =  {\cal B},  \qquad
s_d \,\beta = - \,\lambda,  \qquad   
s_d \,\widetilde \phi_2  = \rho, \quad s_d \,\bar C_2 = -\, m\, \bar \beta, 
\nonumber\\
&& s_d \, C_2 = -\, {\cal B}_1, \qquad
s_d \,\widetilde \phi_\mu = -\, \big (\partial_\mu \bar C_2 - m\, \bar C_\mu \big ), \qquad
s_d \,\widetilde \Phi_{\mu\nu} = +\, m\, \big (\partial_\mu \bar C_\nu - \partial_\nu \bar C_\mu \big ),
\nonumber\\
&&  
s_d \,\big[\rho,  \,\lambda , \,\phi_\mu, \, \phi_{(1, 2)},\bar \beta,\,  \, B,\, {\cal B}, \,\, B_1,\, {\cal B}_1,\,
\, (\partial \cdot A), \,\bar C_1, \,B_\mu, \, {\cal B}_\mu,
(\partial^\nu B_{\nu\mu})  \big] = 0,
\end{eqnarray}
\begin{eqnarray}\label{16}
&&  s_b \,B_{\mu\nu} = - \,\big (\partial_\mu C_\nu - \partial_\nu C_\mu \big ), \quad 
s_b \, C_\mu  = - \,\partial_\mu \beta, \qquad s_b\, \bar C_\mu = B_\mu, \quad s_b\, \phi_1 = m\, C_1, \nonumber\\
&& s_b \,\bar \beta = - \,\rho, \qquad s_b \,\phi_\mu = \partial_\mu C_2 - m\, C_\mu,  \qquad 
s_b \,\Phi_{\mu\nu} = -\, m\, \big (\partial_\mu C_\nu - \partial_\nu C_\mu \big ), 
\nonumber\\
&& s_b\, C_2 = - \,m\,\beta, \qquad s_b\, \bar C_1 =  B, 
\quad s_b \,\phi_2 = \lambda, \qquad s_b\, A_\mu = \partial_\mu C_1, \qquad s_b\, \bar C_2 = B_1,  
\nonumber\\
&& s_b \,\big[ \rho,  \lambda,  B,\, {\cal B},\, B_1,\, {\cal B}_1,\,\widetilde \phi_\mu, \, \widetilde \phi_{(1, 2)}, \, \beta,\, C_1, B_\mu,\, {\cal B}_\mu, \,
(\varepsilon_{\mu\nu\sigma}  \partial^\nu A^\sigma),  (\varepsilon_{\mu\nu\sigma}  \partial^\mu B^{\nu\sigma})  \big] = 0, 
\end{eqnarray}
the Lagrangian density  $ {\cal L}_{(B, {\cal B})}$ transforms to the {\it total} spacetime derivatives. To prove this,  for 
sake of readers' convenience, 
we quote the BRST symmetry transformations for the Lagrangian densities ${\cal L}^{(FP)}_{(B, {\cal B}}$ 
and ${\cal L}^{(NG)}_{(B, {\cal B})} $ separately and independently.

In the {\it above} context, 
first of all, we focus on the BRST  transformations and observe that the FP-ghost and non-ghost parts of the Lagrangian
density $ {\cal L}_{(B, {\cal B})}$ transform as:
\begin{eqnarray}\label{17}
s_b \, {\cal L}^{(FP)}_{(B, {\cal B})} &=& \partial_\mu \Big [\dfrac{1}{2}\, \rho\, \partial^\mu \beta \Big ] + \Big (\partial^\mu C_2 - m\, C^\mu \Big )
\partial_\mu B_1 - m\,  \Big (\partial^\mu C_2 - m\, C^\mu \Big )\, B_\mu  - \dfrac{m}{2}\, \lambda\, B_1\nonumber\\
&+& m^2\, B\, C_1 - \partial_\mu B \, \partial^\mu C_1 
-  \Big (\partial^\mu C^\nu  - \partial^\nu C^\mu \Big )\, \partial_\mu B_\nu  - \dfrac{1}{2}\,\lambda \,(\partial_\mu B^\mu),\nonumber\\
s_b \, {\cal L}^{(NG)}_{(B, {\cal B})} &=& \partial_\mu \Big [m\, \varepsilon^{\mu\nu\sigma}\, C_1 \, \partial_\nu \widetilde \phi_\sigma
+ \Big (\partial^\mu C_2 - m\, C^\mu \Big )\, B_1 - \Big (\partial^\mu C^\nu  - \partial^\nu C^\mu \Big )\, B_\nu \Big ] \nonumber\\
&-&  B\, \Box C_1 - m^2\,B\, C_1
+ \Big (\partial^\mu C^\nu  - \partial^\nu C^\mu \Big )\, \partial_\mu B_\nu -  \Big (\partial^\mu C_2 - m\, C^\mu \Big )\, \partial_\mu B_1   \nonumber\\
&+& \dfrac{m}{2}\, \lambda\, B_1 + m\,  \Big (\partial^\mu C_2 - m\, C^\mu \Big )\, B_\mu  - \dfrac{1}{2}\,B^\mu\, \partial_\mu  \lambda.
\end{eqnarray}
It is straightforward to note that the sum of the above transformations leads to 
\begin{eqnarray}\label{18}
s_b  \, {\cal L}_{(B, {\cal B})} &=& \partial_\mu \Big [m\, \varepsilon^{\mu\nu\sigma}\, C_1 \, \partial_\nu \widetilde \phi_\sigma
+ \Big (\partial^\mu C_2 - m\, C^\mu \Big )\, B_1 - \Big (\partial^\mu C^\nu  - \partial^\nu C^\mu \Big )\, B_\nu \nonumber\\
&+& \dfrac{1}{2}\, \rho\, \partial^\mu \beta - \dfrac{1}{2}\, \lambda\, B^\mu - B\, \partial^\mu C_1 \Big ],
\end{eqnarray}
which establishes that the action integral (i.e.  $S = \int d^3 x\,{\cal L}_{(B, {\cal B})}  $, corresponding to the 
the Lagrangian density  $ {\cal L}_{(B, {\cal B})}$, remains invariant under the infinitesimal, continuous and off-shell nilpotent
BRST symmetry transformations that have been listed in equation (16).

Against the backdrop of the above discussions, we would like to point out that, under the co-BRST symmetry transformations [cf. Eq. (15)],
the  Lagrangian densities ${\cal L}^{(FP)}_{(B, {\cal B}}$ 
and ${\cal L}^{(NG)}_{(B, {\cal B})} $ [of the {\it total} Lagrangian density  $ {\cal L}_{(B, {\cal B})}$] transform separately
as follows:
\begin{eqnarray}\label{19}
s_d \, {\cal L}^{(FP)}_{(B, {\cal B})} &=& \partial_\mu \Big [\dfrac{1}{2}\, \lambda\, \partial^\mu \bar \beta \Big ] 
+ \Big (\partial^\mu \bar C_2 - m\, \bar C^\mu \Big )
\partial_\mu {\cal B}_1 - m\,  \Big (\partial^\mu \bar C_2 - m\, \bar C^\mu \Big )\, {\cal B}_\mu  + \dfrac{m}{2}\, \rho\, {\cal B}_1\nonumber\\
&-& m^2\, {\cal B}\, \bar C_1 + \partial_\mu {\cal B} \, \partial^\mu \bar  C_1 + \dfrac{1}{2}\,\rho \,(\partial_\mu {\cal B}^\mu),\nonumber\\
s_d \,{\cal L}^{(NG)}_{(B, {\cal B})} &=&\partial_\mu \Big [m\, \varepsilon^{\mu\nu\sigma}\, \bar C_1 \, \partial_\nu \phi_\sigma
+ \big (\partial^\mu \bar C_2 - m\, \bar C^\mu \big )\, {\cal B}_1 - \big (\partial^\mu \bar C^\nu  - \partial^\nu \bar C^\mu \big )\, {\cal B}_\nu \nonumber\\
&+& \dfrac{1}{2}\, \lambda\, \partial^\mu \bar \beta + \dfrac{1}{2}\, \rho\, {\cal B}^\mu 
- m\, \widetilde \phi_1\, \partial^\mu \bar C_1 - \dfrac{m^2}{2} \,\varepsilon^{\mu\nu\sigma}\, \bar C_1\, B_{\nu\sigma}\Big ] \nonumber\\
&+&  {\cal B}\, \Box \bar C_1 + m^2\,{\cal B}\, \bar C_1
+ \Big (\partial^\mu \bar C^\nu  - \partial^\nu \bar C^\mu \Big )\, \partial_\mu {\cal B}_\nu 
-  \Big (\partial^\mu \bar C_2 - m\, \bar C^\mu \Big )\, \partial_\mu {\cal B}_1   \nonumber\\
&-& \dfrac{m}{2}\, \rho\, {\cal B}_1 + m\,  \Big (\partial^\mu \bar C_2 - m\, \bar C^\mu \Big )\, {\cal B}_\mu  + \dfrac{1}{2}\,{\cal B}^\mu\, \partial_\mu  \rho.
\end{eqnarray}
It is crystal clear that the sum of the above transformations yields the transformation for  the total Lagrangian density  $ {\cal L}_{(B, {\cal B})}$
 as follows
 \begin{eqnarray}\label{20}
s_d \, {\cal L}_{(B, {\cal B})} &=& \partial_\mu \Big [m\, \varepsilon^{\mu\nu\sigma}\, \bar C_1 \, \partial_\nu \phi_\sigma
+ \big (\partial^\mu \bar C_2 - m\, \bar C^\mu \big )\, {\cal B}_1 - \big (\partial^\mu \bar C^\nu  - \partial^\nu \bar C^\mu \big )\, {\cal B}_\nu \nonumber\\
&+& \dfrac{1}{2}\, \lambda\, \partial^\mu \bar \beta + \dfrac{1}{2}\, \rho\, {\cal B}^\mu + {\cal B}\, \partial^\mu \bar C_1 
- m\, \widetilde \phi_1\, \partial^\mu \bar C_1 - \dfrac{m^2}{2} \,\varepsilon^{\mu\nu\sigma}\, \bar C_1\, B_{\nu\sigma}\Big ],
\end{eqnarray} 
which establishes that infinitesimal, continuous and off-shell nilpotent co-BRST transformations (15) are the  
{\it symmetry} transformations for the action integral (i.e.  $S = \int d^3 x\,{\cal L}_{(B, {\cal B})}  $) due to the validity of 
Gauss's divergence theorem, because of which, all the physical fields (present 
on the r.h.s. of our equation (20) in the square bracket)
vanish off as $x \to \infty $.

We end this section with the following remarks. First of all, we observe that the total kinetic terms for the Abelian 1-form and 2-form gauge fields
(owing their origin to the exterior derivative of differential geometry) remain invariant under the BRST symmetry transformations [cf. Eq. (16)]. On the
other hand, it is the {\it total} gauge-fixing terms for the  Abelian 1-form and 2-form gauge fields (which are derived from (i) the application of the 
co-exterior derivative of differential geometry, and (ii) inclusion of the St{\" u}ckelberg fields as well as the additional fields
due to reducibility properties)  remain invariant under the co-BRST symmetry transformations. Second, the off-shell nilpotent BRST and co-BRST symmetry
transformations do {\it not} anticommute with each-other. In fact, the anticommutator of these nilpotent symmetry operators define a 
bosonic symmetry operator in our theory which is {\it internal} in nature
and it has nothing to do with the spacetime symmetry transformation. Thus, these two nilpotent symmetry transformations operators are 
quite {\it different} from a couple of  nilpotent
$\mathcal {N} = 2 $ SUSY transformation operators whose anticommutator leads to the spacetime translation of the field on which  it operates.
Finally, the interplay between the discrete duality symmetry transformation operator [cf. Eq. (14)] and the 
off-shell nilpotent (co-)BRST symmetry
transformation operators [cf. Eqs. (15),(16)] leads to the  very interesting relationship, namely;
operators as
\begin{eqnarray}\label{21}
 s_d \, \Phi &=& \pm\, *\, s_b \, *\, \Phi, \qquad \Phi = B_{\mu\nu}, A_\mu,  B_\mu, {\cal B}_\mu,  \bar C_\mu,  C_\mu, \phi_\mu, \widetilde \phi_\mu, \nonumber\\
&& \phi_{(1, 2)},  
\widetilde \phi_{(1, 2)},
B,  {\cal B},  B_1, {\cal B}_1, \bar \beta,  \beta, \bar C_{(1, 2)},  C_{(1, 2)}, \rho, \lambda,  
\end{eqnarray}
where the mathematical symbol $*$ stands for the discrete duality symmetry transformation operators that have been listed in equation (14) and
the generic field $\Phi $ denotes {\it all} the fields that are present in the total Lagrangian density  $ {\cal L}_{(B, {\cal B})}
=  {\cal L}^{(NG)}_{(B, {\cal B})} + {\cal L}^{(FP)}_{(B, {\cal B})}$ [cf. Eqs. (12),(13)]
of our present 3D BRST-quantized theory. The The ($\pm $) signs, 
on the r.h.s. of the above equation (21), are dictated by a couple of successive operations 
of the discrete duality symmetry transformation operators [cf. Eq. (14)]  on the generic field $\Phi$ of the {\it duality} invariant\footnote{Our results, 
that are present 
in equations (21) and (22), provide the physical realization of one of the very important mathematical relationship (i.e. $\delta = \pm\, *\, d\, * $) 
that exists between
the nilpotent (i.e. $\delta^2 = 0, \; d^2 = 0 $) (co-)exterior derivatives $(\delta)d $ of differential geometry in terms of the nilpotent (i.e. $s_d^2 = 0,\;
s_b^2 = 0$) continuous (co-)BRST symmetry tranformations [cf. Eqs. (2),(3)] and the discrete duality symmetry tranformation operators 
that are present in equation (14) for our 3D BRST-quantized theory.} 
total Lagrangian density $ {\cal L}_{(B, {\cal B})}
=  {\cal L}^{(NG)}_{(B, {\cal B})} + {\cal L}^{(FP)}_{(B, {\cal B})}$ [cf. Eqs. (12),(13)]> 
This statement can be mathematically expressed as follows  (see, e.g. [32] for details):
\begin{eqnarray}\label{22}
 * \; \big (*\; \Phi \big ) = \pm\, \Phi.
 \end{eqnarray}
It is an elementary exercise to note that, for all the bosonic fields (including the bosonic ghost field $\beta$ and anti-ghost field $\bar \beta$)
that are present in our (co-)BRST invariant Lagrangian 
density $ {\cal L}_{(B, {\cal B})}$, we have the {\it plus} sign on the r.h.s. of (22) and, hence, in the equation (21), too. 
For instance, it is straightforward to check that: $*\,(*\, B_{\mu\nu}) = +\, B_{\mu\nu} $ for the Abelian 2-form gauge field $B_{\mu\nu}$.
As a consequence, we observe that: $s_d B_{\mu\nu} = +\, *\, s_b\, *\, B_{\mu\nu}$ is true. On the other hand, 
the signs on the r.h.s. of equations (21)  and (22)  are {\it negative} when we take into account the {\it fermionic} 
fields (including auxiliary fields $\rho$ and $\lambda$) of the (co-)BRST invariant Lagrangian density $ {\cal L}_{(B, {\cal B})}$. For instance, 
we can readily check that: 
$*\,(*\, C_{\mu}) = -\, C_{\mu} $ for the Lorentz vector fermionic ghost field $C_\mu $. As a consequence, we have the algebraic relationship between the off-shell nilpotent 
(co-)BRST symmetry transformation operators [cf. Eqs. (2),(3)] as: $s_d C_{\mu} = -\, *\, s_b\, *\, C_{\mu}$ where the symbol $*$
stands for the set of discrete duality symmetry transformation operators that have been listed in
equation (14)  for our (co-)BRST invariant Lagrangian density $ {\cal L}_{(B, {\cal B})}$.
To be precise, these discrete duality symmetry transformation operators are 
present for all the fields  in the non-ghost and ghost-sectors of our BRST-quantized
 field-theoretic   system.


\section{A Bosonic Symmetry Transformation Operator}


We have already pointed out, in our previous section, that there are {\it two } fermionic  
symmetry transformations in our present 3D BRST-quantized theory. These are the infinitesimal and continuous  (co-)BRST symmetry transformations which 
are off-shell {\it nilpotent} of order two. We have also made passing remarks that these fermionic (i.e. off-shell nilpotent) symmetries are 
connected with the exterior and co-exterior derivatives of differential geometry. Thus, it is but natural to think about the existence of a
{\it bosonic} symmetry in our theory which an anticommutator of {\it these} 
two off-shell nilpotent symmetry transformations. It turns out that the non-zero operator: $s_\omega = \{s_b,\, s_d\}$  
defines an infinitesimal
and continuous  bosonic symmetry transformations, under which,  the  fields of our theory transform as:
\begin{eqnarray}\label{23}
&& s_\omega B_{\mu\nu} = \varepsilon_{\mu\nu\sigma}\,\partial^\sigma B  - \big (\partial_\mu {\cal B}_\nu - \partial_\nu {\cal B}_\mu \big ),
 \qquad s_\omega C_\mu = \partial_\mu \lambda, 
\qquad s_\omega \bar C_\mu = \partial_\mu \rho, \nonumber\\
&& s_\omega \phi_\mu =   m \,{\cal B}_\mu - \partial_\mu {\cal B}_1, \quad s_\omega \widetilde \phi_\mu =   m \, B_\mu - \partial_\mu B_1, 
\quad s_\omega C_2 = m \,\lambda, \quad s_\omega \bar C_2 = m \,\rho, \nonumber\\
&& s_\omega A_{\mu} = \partial_\mu {\cal B}- \varepsilon_{\mu\nu\sigma}\,\partial^\nu B^\sigma, 
\qquad s_\omega \phi_1 = m\, {\cal B}, \qquad s_\omega \widetilde \phi_1 = m\, B,\nonumber\\
&& s_\omega \Big[ \beta, \,\bar \beta,\, \rho,\, \lambda, \, C_1, \,\bar C_1, \, 
B, {\cal B},\, B_1,\, {\cal B}_1,\, \phi_{2},\, \widetilde \phi_{2},\, B_\mu, \, {\cal B}_\mu, \,
\phi_\mu,\, \widetilde \phi_\mu  \Big] = 0. 
\end{eqnarray}
We observe  that the total Lagrangian densities ${\cal L}_{(B, {\cal B})}
=  {\cal L}^{(NG)}_{(B, {\cal B})} + {\cal L}^{(FP)}_{(B, {\cal B})}$ [cf. Eqs. (12),(13)] 
transform, under the infinitesimal and continuous bosonic symmetry transformation $s_\omega$ to the total spacetime derivative. However, the algebra is 
slightly involved to corroborate this statement. Thus, for readers' convenience, we adopt a simpler 
and straightforward method to compute $s_\omega {\cal L}_{(B, {\cal B})}$
where we  take into account (i) the definition of the bosonic symmetry operator $s_\omega = \{s_b,\, s_d\} \equiv s_b\, s_d + s_d \, s_b$, 
and (ii) our observations in 
equations (18) and (20) of our previous section
that correspond to the computations $s_b  {\cal L}_{(B, {\cal B})} $ and $s_d  {\cal L}_{(B, {\cal B})}$.

Against the backdrop of the above paragraph,  taking into account our (i) our observations in equations (18) as well as(20), and (ii) 
the explicit (co-)BRST symmetry transformation operators [cf. Eqs. (15),(16)],
we obtain the following expressions, in a straightforward  fashion, for $ s_d\, s_b  {\cal L}_{(B, {\cal B})} $ 
and $s_b\, s_d  {\cal L}_{(B, {\cal B})}$, namely;
\begin{eqnarray}\label{24}
&& s_d\,s_b \; {\cal L}_{(B, {\cal B})} = \partial_\mu \Big [m\, \varepsilon^{\mu\nu\sigma}\, {\cal B}\, (\partial_\nu \widetilde \phi_\sigma) 
- m^2\, \varepsilon^{\mu\nu\sigma}\, C_1\, (\partial_\nu \bar  C_\sigma)
+ m\,B_1\, {\cal B}^\mu  \nonumber\\
&+& \dfrac{1}{2}\, \rho\, \partial^\mu \lambda  + \big (\partial^\mu {\cal B}^\nu  - \partial^\nu {\cal B}^\mu \big ) \, B_\nu  
- B\, \partial^\mu {\cal B}  - B_1\, \partial^\mu {\cal B}_1\Big ],
\end{eqnarray}
 \begin{eqnarray}\label{25}
&& s_b\,s_d \; {\cal L}_{(B, {\cal B})} = \partial_\mu \Big [m\, \varepsilon^{\mu\nu\sigma}\, B \, (\partial_\nu \phi_\sigma) 
- m\, \varepsilon^{\mu\nu\sigma}\, \phi_1 \, (\partial_\nu B_\sigma) - m^2 \, \varepsilon^{\mu\nu\sigma}\, C_1\, (\partial_\nu \bar  C_\sigma)
- \dfrac{m^2}{2}\,B\, B_{\nu\sigma} \nonumber\\
&+& \dfrac{1}{2}\, \lambda \, \partial^\mu \rho + {\cal B}\, \partial^\mu B_1 - m\, \widetilde \phi_1 \, \partial^\mu B
- \big (\partial^\mu B^\nu  - \partial^\nu B^\mu \big ) \, {\cal B}_\nu + \big (\partial^\mu B_1 - m\, B^\mu \big )\, {\cal B}_1 \Big ],
\end{eqnarray} 
which explicitly demonstrate that both the above transformations (i.e. $s_d\,s_b  {\cal L}_{(B, {\cal B})} $ and $s_b\, s_d  {\cal L}_{(B, {\cal B})}$)
are found to be total spacetime derivatives for obvious reasons [cf. Eqs. (18),(20)].  The sum of the above equations leads to 
the bosonic symmetry transformations for total 
Lagrangian density ${\cal L}_{(B, {\cal B})}=  {\cal L}^{(NG)}_{(B, {\cal B})} + {\cal L}^{(FP)}_{(B, {\cal B}}$ [cf. Eqs. (12),(13)]  as follows:
\begin{eqnarray}\label{26}
&& s_\omega  \;{\cal L}_{(B, {\cal B})} = \partial_\mu \Big [m\, \varepsilon^{\mu\nu\sigma}\, {\cal B}\, (\partial_\nu \widetilde \phi_\sigma) 
- 2\,m^2\, \varepsilon^{\mu\nu\sigma}\, C_1\, (\partial_\nu \bar  C_\sigma)
+ m\,B_1\, {\cal B}^\mu - m\, \varepsilon^{\mu\nu\sigma}\, \phi_1 \, (\partial_\nu B_\sigma) \nonumber\\
&+& \dfrac{1}{2}\, \rho\, \partial^\mu \lambda  + \big (\partial^\mu {\cal B}^\nu  - \partial^\nu {\cal B}^\mu \big ) \, B_\nu  
- B\, \partial^\mu {\cal B}  - B_1\, \partial^\mu {\cal B}_1
+ m\, \varepsilon^{\mu\nu\sigma}\, B \, (\partial_\nu \phi_\sigma) 
 - \dfrac{m^2}{2}\,B\, B_{\nu\sigma} \nonumber\\
&+& \dfrac{1}{2}\, \lambda \, \partial^\mu \rho + {\cal B}\, \partial^\mu B_1 - m\, \widetilde \phi_1 \, \partial^\mu B
- \big (\partial^\mu B^\nu  - \partial^\nu B^\mu \big ) \, {\cal B}_\nu + \big (\partial^\mu B_1 - m\, B^\mu \big )\, {\cal B}_1 \Big ].
\end{eqnarray}
The above observation demonstrates that the action integral $S = \int d^4x\, {\cal L}_{(B, {\cal B})}$, corresponding to 
the total Lagrangian density ${\cal L}_{(B, {\cal B} )}=  {\cal L}^{(NG)}_{(B, {\cal B})} + {\cal L}^{(FP)}_{(B, {\cal B})}$ [cf. Eqs. (12),(13)]
 for our 3D BRST-quantized theory, 
remains invariant under $s_\omega$ due to the validity of Gauss's divergence theorem (because of which, all the physical fields
that are present in the square bracket
of the above equation (26), vanish off as $x\to \pm\, \infty $).

We end this section with a couple of interesting remarks. First of all, we note that if we use the off-shell nilpotency (i.e. $s_{(d)b}^2 = 0 $)
of the (co-)BRST symmetry transformation operators [cf. Eqs. (15),(16)], we observe that the bosonic symmetry transformation operator 
$s_\omega = s_b\, s_d + s_d\, s_b \equiv \{ s_b, \; s_d \}$ 
commutes with {\it both} the nilpotent symmetry transformation operators $s_{(d)b}$ from which it is constructed, namely;
 \begin{eqnarray}\label{27}
\big [s_\omega, \; s_b \big ] =  s_b\, s_d\, s_b -  s_b\, s_d\, s_b = 0, \qquad 
\big [s_\omega, \; s_b \big ] =  s_d\, s_b\, s_d -  s_d\, s_b\, s_d = 0.
\end{eqnarray}
Second, a close look at the infinitesimal and continuous bosonic symmetry transformations in equation (23) 
for our 3D BRST-quantized {\it combined} field-theoretic system demonstrate that (i) the  (anti-)ghost fields $(\bar C_1)C_1 $
corresponding to Abelian 1-form massive gauge field $A_\mu$, (ii) the (pseudo-)scalar fields $(\widetilde \phi_2)\phi_2$ related to the
Abelian 2-form massive gauge field $B_{\mu\nu}$, (iii) the bosonic (anti-)ghost fields $(\bar \beta)\beta $
connected to the FP-ghost part of the Abelian 2-form massive gauge field $B_{\mu\nu}$, and (iv) all the bosonic/fermionic auxiliary fields,
do {\it not} transform under the bosonic symmetry transformation operator $s_\omega$ [cf. Eq. 23)].\\



\section{ Ghost-Scale Symmetry Transformation Operator}

 We have the presence of a {\it continuous} bosonic 
symmetry in our theory which is known as the ghost-scale symmetry transformation
because its transformation parameter is global (i.e. spacetime independent) in nature. In addition, this global parameter exists in the form of 
exponentials for various kinds of (anti-)ghost fields of our theory (along with their ghost numbers
as numerals in the exponent). Hence, it is called as the ``scale'' 
symmetry transformation (which is {\it different} from the gauge symmetry transformations where an $i$ factor exists in the exponential).
This symmetry is confined to the fields present in the 
Faddeev-Popov ghost sector (i.e.  ${\cal L}^{(FP)}_{(B, {\cal B})}$) of the {\it total} Lagrangian density. The 
characteristic features of the ghost-scale   transformation are the fact that (i) {\it only} the (anti-)ghost fields 
transform (according to their ghost numbers) and the {\it rest} of the {\it ordinary} physical fields of the theory do {\it not} transform at all
and (ii) the (anti-)ghost fields transform to themselves because the 
global scale transformation parameter is {\it bosonic} in nature.

For our present 3D BRST-quantized theory, 
we have the following ghost-scale symmetry transformations (with $\Sigma$ as the spacetime independent scale parameter), namely;  
\begin{eqnarray}\label{28}
&& C_\mu \to e^{+ \Sigma} \, C_\mu, \quad \bar C_\mu \to e^{- \Sigma} \, \bar C_\mu, \quad
 C_{(1, 2)} \to e^{+ \Sigma} \, C_{(1, 2)}, \quad  \bar C_{(1, 2)} \to e^{- \Sigma} \, \bar C_{(1, 2)}, \nonumber\\
&& \beta \to e^{+2 \Sigma} \, \beta, \quad \bar \beta \to e^{-2 \Sigma} \, \bar \beta, \quad \lambda \to e^{+ \Sigma} \, \lambda, 
\quad \rho \to e^{-  \Sigma} \, \rho,\quad \Psi \to e^0\, \Psi, 
\end{eqnarray}
where the symbol $\Psi \equiv B_{\mu\nu},\, A_\mu, \, \phi_\mu,\, \tilde\phi_\mu, \, B_\mu, \,  {\cal B}_\mu, \,  
B,\, {\cal B}, \, B_1, \,  {\cal B}_1, \,  \phi_{(1, 2)}, \, \widetilde\phi_{(1, 2)}$ stands for the {\it generic} ordinary non-ghost (i.e. physical) 
fields of the theory with ghost number equal to 
zero. In the above, the {\it numerals} in the exponent correspond to the {\it ghost numbers} for the specific (anti-)ghost field under consideration.
The infinitesimal version ($s_g$) of the above ghost-scale symmetry transformations [cf. Eq. (28)] is as follows
\begin{eqnarray}\label{29}
&& s_g C_\mu = + \, C_\mu, \qquad  s_g \bar C_\mu = - \, \bar C_\mu, \qquad s_g C_{(1, 2)} = + \, C_{(1, 2)}, \qquad 
s_g \bar C_{(1, 2)} = - \, \bar C_{(1, 2)}, \nonumber\\
&&  s_g \beta = + 2 \, \beta, \qquad  s_g \bar \beta = - 2 \, \bar \beta,  \qquad  s_g \rho = - \, \rho,\qquad s_g \lambda = + \, \lambda,\nonumber\\
&& s_g \Big [ B_{\mu\nu},\, A_\mu, \, \phi_\mu,\, \tilde\phi_\mu, \, B_\mu, \,  {\cal B}_\mu, \,  
B,\, {\cal B}, \, B_1, \,  {\cal B}_1, \,  \phi_{(1, 2)}, \, \widetilde\phi_{(1, 2)} \Big] = 0, 
\end{eqnarray}
where, for the sake of brevity, we have taken the constant (i.e. spacetime independent) global scale parameter $\Sigma = 1$. It is 
an elementary exercise to check that 
$s_g {\cal L}_{(B, {\cal B})} = 0$ which demonstrate that the (co-)BRST invariant Lagrangian density (as well 
as their corresponding action integral) remains invariant under the infinitesimal version (i.e. $s_g$) of the ghost-scale transformations. 
We re-emphasize that, the  
infinitesimal transformations in the above equation, are continuous symmetry transformations that  are {\it bosonic} in nature. As a consequence, 
the bosonic/fermionic fields of our theory transform to themselves under the  infinitesimal (i.e. $s_g$) ghost-scale 
symmetry transformations.

We conclude our present short (but very useful) section with the observation that the infinitesimal version of the ghost-scale symmetry transformation operator
(i.e. $s_g$) satisfies the following algebra with the {\it rest} of the infinitesimal and cretinous symmetry transformation operators of our
BRST-quantized theory, namely;
\begin{eqnarray}\label{30}
[s_g, \; s_b] = +\, s_b, \qquad [s_g, \; s_d] = -\, s_d, \qquad [s_g, \; s_\omega] = 0,
\end{eqnarray} 
 which physically implies that (i) the BRST symmetry transformation operator $s_b$ raises the ghost number of a field when it operates on it, (ii) 
 the co-BRST symmetry transformation operator $s_d$ lowers the ghost number of a field by one on which it acts, and (iii) the bosonic symmetry
 transformation  operator $s_\omega$ keeps the ghost number of a field intact when it acts on it. The meaning and importance of 
 the above equation becomes clear in the context of  differential geometry where the operations of the de Rham 
 cohomological operators on a given $p$-form are similar in nature in the sense  that (i) the operation of the exterior derivative
 changes a $p$-form into ($p + 1$)-form, (ii) the action of the co-exterior derivative
 changes a $p$-form into ($p - 1$)-form, and (iii) the operation of the Laplacian operator 
 keeps a $p$-form as a $p$-form  itself (i.e. it does {\it not} change the degree of a given $p$-form).\\



 \section{Algebraic Structures: Cohomological Operators}

The central objective of our present section is to collect {\it together} all the algebraic structures that have been
 discussed so far amongst the discrete and continuous symmetry transformation operators of our 3D BRST-quantized theory.
 To be precise, we wish to discuss the algebraic structures that are obeyed by (i) the discrete symmetry transformation
 operators [cf. Eq. (14)], (ii) the off-shell nilpotent (co-)BRST symmetry transformation operators [cf. Eqs. (15),(16)],
 (iii) a bosonic symmetry transformation operator [cf. Eq. (23)], and (iv) the infinitesimal and continuous 
 ghost scale symmetry transformation operator [cf. Eq. (30)]. Against this background, we have the following algebraic structures, namely;
 \begin{eqnarray}\label{31}
 &&s_{(d)b}^2 = 0,  \quad s_\omega = \big \{ s_b, \; s_d \big \} \equiv s_b\, s_d + s_d\, s_b, \quad s_d = \pm \, *\, s_b\, *, 
\quad  \big [s_\omega, \; s_b \big ] = 0, \nonumber\\
 &&    
\big [s_\omega, \; s_d \big ] = 0, \quad \big [s_\omega, \; s_g \big ] = 0, \quad
 \big [s_g, \; s_b \big ] = +\, s_b,  \quad
\big [s_g, \; s_d \big ] = -\, s_d,
\end{eqnarray} 
which establish the fact that the bosonic  transformation operator $s_\omega$ commutes with both the 
nilpotent (co-)BRST  transformation operators (from which it is constructed: $ s_\omega = \{ s_b, \; s_d \} $). Furthermore,
it also commutes with the infinitesimal ghost scale symmetry transformation operator $s_g$ [cf. Eq. (30)].
Hence, the bosonic symmetry operator behaves like the Casimir operator  for the entire 
algebra (but {\it not} in the Lie algebraic sense).
The algebra in the above equation (31) is reminiscent of the 
following algebra obeyed by a set of {\it three}  
de Rham cohomological operators (i.e. $d, \; \delta, \; \Delta $)  of differential geometry [18-21]
\begin{eqnarray}\label{32}
&&d^2 = 0, \quad \qquad \delta^2 = 0, \quad \qquad \Delta = \big \{ d, \; \delta \big \} \equiv d\; \delta + \delta\; d, \nonumber\\
&& \big [\Delta, \; d \big ] = 0,  \qquad \big [\Delta, \; \delta \big ] = 0, \qquad  \delta = \pm\, *\, d\, *,
\end{eqnarray}
where $d$ (with $d^2 = 0$) is the exterior derivative, $\delta = \pm\, *\, d\, *$ (with $\delta^2 = 0$) is the 
co-exterior (or dual-exterior) derivative and $\Delta = \{d, \; \delta \}$ is the Laplacian operator. Here the symbol $*$ stands for the 
Hodge duality operator on the compact spacetime 
manifold on which the cohomological operators are defined. The above algebraic structure, satisfied by the de Rham cohomoloigcal
operators ($d, \; \delta, \; \Delta $), is popularly known as the Hodge algebra of differential geometry (see, e.g. [18-21] for details). It is very attractive
to state that the Laplacian operators is the Casimir operator for the entire algebra (32). However, we would hasten to add that the
above Hodge algebra  in equation (32) is {\it not} a Lie algebra and, hence, the Laplacian operator is not 
the Casimir operator in the Lie algebraic sense.

We end this short (but very useful) section with a few  useful remarks. First of all, at the algebraic level, it is very 
tempting to appreciate the similarity between the above algebraic relationships in equations (31) and (32) 
which allow us to state that there is a  one-to-one mapping between the symmetry transformation operators 
($s_b, \; s_d, \; s_\omega $) and the de Rham cohomological operators ($d, \; \delta, \; \Delta$). Second, we have obtained the one-to-one mapping 
because we have considered only the Lagrangian density ${\cal L}_{(B, {\cal B})}$ which is the generalization of
the Lagrangian density ${\cal L}_{(B)}$ that respects (i) a set of {\it four} (i.e. $s_b, \; s_d, \; s_\omega, \; s_g$) infinitesimal and 
continuous symmetry transformations, and (ii) a couple of very useful discrete {\it duality} symmetry transformations [cf. Eq. (14)]. 
However, there is existence of a coupled\footnote{In the coupled  Lagrangian density ${\cal L}_{(\bar B, \bar {\cal B})}$, the linearly
independent combinations of the spacetime derivative terms on the 
additional (pseudo-)scalar fields (i.e. $(\widetilde \phi_2)\phi_2 $) have to be taken into account where these terms
(i.e. $+\, \frac{1}{2}\, \partial_\mu \widetilde \phi_2 $  and  $+\, \frac{1}{2}\, \partial_\mu  \phi_2 $) would appear with
{\it positive} signs (cf. [30,29] for details).}
Lagrangian density ${\cal L}_{(\bar B, \bar {\cal B})}$ (corresponding to the 
Lagrangian density ${\cal L}_{(B, {\cal B})}$ of our present 3D BRST-quantized theory) which would respect the perfect infinitesimal and
continuous anti-BRST, anti-co-BRST, a bosonic and the ghost-scale  (along with a couple of discrete duality) symmetry transformations.
We have {\it not} considered the  Lagrangian density ${\cal L}_{(\bar B, \bar {\cal B})}$ in our present investigation.
If consider {\it both} the coupled Lagrangian densities together, we shall end up with the two-to-one 
mapping between the continuous symmetry transformation operators and the de Rham cohomological operators of differential 
geometry (see, e.g. our earlier works [22-24] and references therein). Finally, the algebraic structures: $[s_g, \; s_\omega] = 0, \;
[s_g, \; s_b  ] = +\, s_b, \; [s_g, \; s_d] = -\, s_d $ have connections with the differentila geometry (which we have discussed
after equation (30) in our previous section).\\

 

\section{Conclusions}

 
 In our present investigation, we have concentrated on the existence of the discrete duality and continuous symmetry transformation operators  for the
3D BRST-quantized version of the St{\" u}ckelberg-modified massive 
{\it combined} field-theoretic system of the free Abelian 1-form and 2-form gauge theories. We have shown that a couple of useful discrete duality
symmetry transformation operators  [cf. Eq. (14)] exist in our theory  which are responsible for (i) the derivation of the appropriate form
of the duality as well as (co-)BRST symmetry invariant Lagrangian density (cf. Sec. 3), and (ii) the physical realization 
(i.e. $s_d = \pm\, *\, s_b\, *$) [cf. Eq. (21)] of the Hodge duality $*$ operator
of differential geometry that connects (i.e. $\delta = \pm \, *\, d\, * $)  the (co-)exterior derivatives (i.e. $(\delta)d $). In addition, we have shown
the existence of a set of {\it four} infinitesimal and continuous symmetry transformation operators out of which {\it two} are the off-shell 
nilpotent (i.e. $s_{(a)d}^2 = 0$) (co-)BRST symmetry transformation operators $s_{(d)b}$
[cf. Eqs. (2),(3)], a bosonic symmetry transformation operator $s_\omega$ [cf. Eq. (23)] 
 which tunes out to be the anticommutator (i.e.  $s_\omega = \{ s_b, \; s_d \}$)
of the above nilpotent symmetry transformation operators 
 and a ghost-scale
symmetry transformation operator [cf. Eq. (29)]. We have derived the algebraic structures of the above symmetry transformation operators (cf. Sec. 7)
and established that {\it these} algebraic structures provide the physical realization of the algebra that is satisfied by the 
de Rham cohomological operators (see, e.g. [18-21]) of differential geometry. To be precise, we note that the
off-shell nilpotent (co-)BRST symmetry transformation operators $s_{(d)b}$ provide the physical realizations of the nilpotent
(i.e. $\delta^2 = 0, \; d^2 = 0$)  (co-)exterior derivatives $(\delta)d$ 
and the bosonic symmetry transformation operator $s_\omega  =  \{ s_b, \; s_d \ \} \equiv s_b\, s_d + s_d\, s_b$ 
leads to the physical realization of the Laplacian operator 
(i. e. $\Delta = \{d, \; \delta \} \equiv d\, \delta + \delta\, d$) of differential geometry.

We would like to highlight the importance of the discrete duality symmetry transformations (14) in our present 3D BRST-quantized theory. First of all,
the Lagrangian density of our present theory (cf. Sec. 3) has been derived taking the help of (i) the BRST-quantized version of the 3D
St{\" u}ckeberg-modified massive Abelian 1-form  and 2-form gauge theories (cf. Appendices A, B),  (ii) the application of the duality 
symmetry transformations (14) on it, and
(iii) having a  close look at the BRST-quantized version of the Lagrangian density of our earlier work [23] on the BRST-quantized version of the
 St{\" u}ckeberg-modified massive 4D Abelian 2-form gauge theory. Second, we find that the presence of the duality symmetry in our theory
enforces the rest masses of the Abelian 1-form and 2-from gauge fields to be {\it equal}. Third, we note that the nilpotent co-BRST symmetry 
transformation operator can be obtained [cf. Eq. (21)]
from the nilpotent BRST symmetry transformation operator  by using the duality
symmetry transformation operators. Finally, the duality symmetry operators, defined in equation (14), are the analogues of the Hodge duality $*$ operator of 
differential geometry in the mathematical relationship: $\delta = \pm \, *\, d\, * $ that connects the  
(co-)exterior derivatives $(\delta)d$. To be precise, this relationship is physically realized [cf. Eq. (21)] in terms of the interplay between
the discrete duality symmetry
transformation operators [cf. Eq. (14)] and the infinitesimal, continuous and 
off-shell nilpotent (i.e. $s_{(d)b}^2 = 0 $) version of the (co-)BRST symmetry
transformation operators $s_{(d)b}$ [cf. Eqs. (2),(3)].

We would like to comment on the existence of a few fields 
(i.e. $\widetilde \phi_{(1, 2)}, \; \widetilde \phi_\mu $) with the {\it negative} kinetic terms in our theory (cf. Sec. 3). First of all, we focus on the
existence of the
(pseudo-)scalar fields $(\widetilde \phi_{(1, 2)})\phi_{(1, 2)}$. We find that there is relative  sign difference in their kinetic terms (cf. Appendix C)
to maintain the discrete duality
symmetry transformations ($\widetilde \phi_{(1, 2)} \to \pm\,i\, \phi_{(1, 2)}, \; \phi_{(1, 2)} \to  \mp\,i\, \widetilde \phi_{(1, 2)} $) 
that are present in equation (14). To be precise,
we observe that the scalar fields $\phi_{(1, 2)}$ carry the {\it positive} kinetic terms. On the other hand, the kinetic terms for the pseudo-scalar fields 
$\widetilde \phi_{(1, 2)} $
are  {\it negative}. However, it is very interesting 
to point out that both  these pairs of fields obey the Klein-Gordon equation of motion
[i.e. $(\Box + m^2)\, \widetilde \phi_{(1, 2)} = 0, \; (\Box + m^2) \, \phi_{(1, 2)} = 0$]. Hence, both of them represent
the relativistic particles with rest masses equal to $m$. The pseudo-scalar fields, with negative kinetic terms, are the ``exotic'' fields which correspond to
the ``phantom'' fields of the cyclic, bouncing and self-accelerated cosmological models of the Universe (see,  e.g. [33-38] and references therein). 
However, in our present 3D BRST-quantized theory, these pseudo-scalar fields $\widetilde \phi_{(1, 2)}$ represent, in reality,   
a {\it single} elementary particle as a candidate for the ``phantom'' field  because {\it both} of them carry the same rest mass $m$
(see, Appendix C below for more discussions). Such 
fields (with negative kinetic terms) are also
possible candidate for dark matter (see,  e.g. [39,40] and references therein). Now we would like to dwell a bit on the existence of the
axial-vector field (i.e. $\widetilde \phi_\mu $) and St{\" u}ckelberg vector field
($ \phi_\mu $) that are present in our 3D BRST-quantized theory that is described by the Lagrangian density 
${\cal L}_{(B, {\cal B})} $ (cf. Sec. 3). Even though there is a relative sign difference between the kinetic terms for these
(axial-)vector fields [cf. Eq. (12)], {\it neither} of them are the possible candidates for the ``phantom'' fields and/or dark matter
because, in a very recent publication [41] on the 4D BRST-quantized version of the combined field-theoretic system of 
the Abelian 1-form and 3-form gauge theories,
it has been shown that there is {\it no} relative sign difference between the kinetic terms of the (axial-)vector fields
that exist
in {\it this} 4D BRST-quantized theory.

In our present investigation, we have {\it not} computed the Noether conserved (co-)BRST charges which are the generators for the 
infinitesimal, continuous and nilpotent (co-)BRST symmetry transformations [cf. Eqs. (2),(3)]. In addition, we have 
{\it not} discussed the anti-co-BRST and anti-BRST symmetry transformations (corresponding to 
our present BRST and co-BRST symmetry transformations)
which are essential for the {\it complete} description of a
properly BRST-quantized theory. To prove our present 3D BRST-quantized system to be a tractable field-theoretic example for
Hodge theory, it is very crucial to discuss {\it all} the possible continuous and discrete symmetry transformation operators
and discuss their algebraic structure. Furthermore, it is very important to derive all the Noether conserved charges
(corresponding to the continuous symmetry transformations) 
and find out their algebraic structure and to establish their relevance to cohomological
operators of differential geometry (at the algebraic level). These are some of the issues we envisage to follow in our future endeavor(s)
to establish, for the fist-time, that our present 3D BRST-quantized system is an {\it odd} dimensional (i.e. $ D= 3$) massive field-theoretic
model of Hodge theory.


\vskip 0.5 cm 
\begin{center}
{\bf Appendix A: \bf St{\" u}ckelberg-Modified Massive Abelian 1-From Gauge Theory: First-Class Constraints, Gauge and (Anti-)BRST Symmetries}\\
\end{center}

\vskip 0.5 cm

\noindent
The central objective of our present Appendix is to prove that the St{\" u}ckelberg-modified massive Abelian 1-from {\it classical} gauge theory
is endowed with the first-class constraints in the terminology of Dirac's prescription for the classification scheme of constraints. Toward this goal in mind, 
we begin with the following {\it original} Lagrangian density (i.e. ${\cal L}_{(0)}^{(1)}$) for the D-dimensional bosonic Abelian 1-form
[i.e. $A^{(1)} = A_\mu\, (dx^\mu)$] massive field $A_\mu$, namely; 
\[
{\cal L}_{(0)}^{(1)} = -\, \dfrac{1}{4}\, F^{\mu\nu}\, F_{\mu\nu} + \dfrac{m_1^2}{2} \, A_\mu \, A^\mu,
\eqno(A.1)
\]
where (i) the superscript $(1)$ denotes that we are dealing with the massive Abelian 1-form theory, (ii) the subscript $(0)$ stands for the
original Lagrangian density, (iii) the field-strength tensor $F_{\mu\nu} = \partial_\mu A_\nu - \partial_\nu A_\mu$ is derived from the Abelian
2-form $F^{(2)} = d\, A^{(1)} \equiv \frac{1}{2!}\, F_{\mu\nu}\, (dx^\mu \wedge dx^\nu)$ where $d$ (with $d^2 = 0$) is the exterior derivative of
differential geometry [18-21], and (iv) the notation $m_1$ stands for the {\it rest} mass of the bosonic Abelian 1-form field $A_\mu$. The 
starting Lagrangian density (1) does {\it not} respect the gauge symmetry transformations because it is endowed with the second-class constraints in the
terminology of Dirac's prescription for the classification scheme of constraints [42-49]. We use, at this stage,
 the following replacement for the field $A_\mu$ due to the St{\" u}ckelberg formalism [31]
\[
A_\mu (x) \to A_\mu (x) - \dfrac{1}{m_1} \, \partial_\mu \phi_1 (x),
\eqno(A.2)
\]
where the pure bosonic scalar field $\phi_1$ is the St{\" u}ckelberg field. The substitution of $(A.2)$ into $(A.1)$ leads to the derivation of the
St{\" u}ckelberg-modified Lagrangian density [i.e. ${\cal L}_{(S)}^{(1)}$],
from the {\it original} Lagrangian density ($A.1$), as follows
\[
{\cal L}_{(0)}^{(1)} \to {\cal L}_{(S)}^{(1)} = -\, \dfrac{1}{4}\, F^{\mu\nu}\, F_{\mu\nu} 
+ \dfrac{m_1^2}{2} \, A_\mu \, A^\mu - \, m_1\, A_\mu \, \partial^\mu \phi_1
+ \dfrac{1}{2}\, \partial_\mu \phi_1 \, \partial^\mu \phi_1,
\eqno(A.3)
\]
which respects (i.e. $\delta_g \,{\cal L}_{(S)}^{(1)} = 0 $)  the following infinitesimal and continuous 
{\it classical} gauge symmetry transformations ($\delta_g $)
under which the massive bosonic 1-form field $A_\mu$ and St{\" u}ckelberg's pure scalar field $\phi$ transform as follows
\[
\delta_g \,A_\mu (x) = \partial_\mu \Lambda (x), \qquad \quad \delta_g \,\phi_1 (x) = +\, m_1 \, \Lambda (x),
\eqno(A.4)
\]
where $\Lambda (x) $ is the infinitesimal local gauge transformation parameter. In other words, the second-class constraints (connected with 
the original Lagrangian density ${\cal L}_{(0)}^{(1)}$) have been converted into the first-class constraints due to the presence of 
St{\" u}ckelberg's scalar field $\phi_1$. These first-class constraints are responsible
for the gauge symmetry transformations in equation ($A.4$) that are respected by the St{\" u}ckelberg-modified Lagrangian density ($A.3$).

Against the backdrop of the above paragraph, first of all, we note that we have the following expressions for the canonical conjugate momenta
(i.e. $\Pi^\mu_{(A)} $ and $\Pi_{(\phi_1)} $) w.r.t. the massive Abelian 1-form bosonic field $A_\mu$ and the pure  St{\" u}ckelberg
scalar field $\phi_1$, namely;
\[
\Pi^{\mu}_{(A)} = \frac {\partial {\cal L}^{(1)}_{(S)}}{\partial (\partial_0 A_{\mu})} = 
-\, F^{0\mu}  \;\;\Longrightarrow \;\; \Pi^{0}_{(A)}  = -\, F^{00} \approx 0, \quad
\Pi^{i}_{(A)} = - F^{0i} \equiv +\, F^{i0},
\] 
\[
\Pi_{(\phi_1)} = \frac {\partial {\cal L}^{(1)}_{(S)}}{\partial (\partial_0 \phi)} = \partial^0 \phi_1 - \, m_1\, A^0 \equiv 
\partial_0 \,\phi_1 - \, m_1\, A_0,
\eqno(A.5)
\]
where the symbol $\approx 0$ stands for weakly zero in the language of Dirac's constraint analysis\footnote{It is an elementary exercise to check that
for our 3D system, described by the Lagrangian density: 
${\cal L}_{(3D)}^{(1)} = -\, \frac{1}{4}\, F^{\mu\nu}\, F_{\mu\nu} + \frac{m_1^2}{2} \, A_\mu \, A^\mu
 \equiv  -\, \frac{1}{2}\, \varepsilon^{\mu\nu\sigma}\, (\partial_\nu A_\sigma)\, 
\varepsilon_{\mu\alpha\beta}\,(\partial^\alpha A^\beta) + \frac{m_1^2}{2} \, A_\mu \, A^\mu$ [cf. Eq. ($A.12$) below], 
the canonical conjugate momenta  $\Pi^\mu_{(A)} $ w.r.t 
field $A_\mu$, is:
$\Pi^\mu_{(A)} = -\, \varepsilon^{\lambda 0 \mu} \, \varepsilon_{\lambda\alpha\beta} \, \partial^\alpha A^\beta = - \, F^{0\mu}$.}. 
Thus, we have the primary constraint 
$\Pi^{0}_{(A)} \approx 0 $ on our theory whose time-evolution invariance would lead to the derivation of the secondary constraint. The
Hamiltonian formalism is the conventional approach to demand the time-evolution invariance of the primary constraint. However, for our simple as well as 
well-studied system, the Lagrangian formalism is good enough (see, e.g. [47]) where the 
following EL-EoM w.r.t. $A_\mu$ field, namely;
\[
\partial_\mu F^{\mu\nu} = m_1\, \partial^\nu \phi_1 - m_1^2\, A^\nu 
\quad \Rightarrow \quad \partial_0 F^{00} + \partial_i F^{i0} = m_1\, \partial_0 \,\phi_1 - m_1^2\, A_0,
\eqno(A.6)
\]
plays a crucial role in finding out the time-evolution invariance of the primary constraint:
\[
\partial_0 F^{00} + \partial_i F^{i0} = m_1\, \partial_0 \phi_1 - m_1^2\, A_0 \quad \Rightarrow \quad
\partial_0 \Pi^0_{(A)} = \partial_i  \Pi^i_{(A)} - m_1 \, \Pi_{(\phi_1)}.
\eqno(A.7)
\]
Thus, the secondary constraint on our theory is as follows:
\[
\partial_0 \Pi^0_{(A)} = \partial_i  \Pi^i_{(A)} - m_1 \, \Pi_{(\phi_1)} \approx 0.
\eqno(A.8)
\]
Since {\it both} the constraints (i.e. $\Pi^{0}_{(A)} \approx 0 $ and $\partial_i  \Pi^i_{(A)} - m_1 \, \Pi_{(\phi_1)} \approx 0 $) 
are expressed in terms of the canonical conjugate momenta [cf. Eq. $(A.5)$],
they commute with each-other as per the standard rules of the equal-time canonical  commutation relations. Hence, these primary and secondary
constraints are of the first-class variety in the terminology of Dirac's prescription for the classification scheme of constraints (see, e.g. [42-49]).

Before we end this Appendix, we would like to pinpoint a few important issues  that are connected with the generalizations of the 
infinitesimal and continuous gauge symmetry transformations ($A.4$)
to their counterparts infinitesimal, continuous and off-shell nilpotent (i.e. $s^2_{(a)b} = 0$)
anti-BRST  ($s_{ab} $)  and BRST ($s_b$) symmetry transformations [$s_{(a)b}$] as 
\[
s_{ab}\, A_\mu  = \partial_\mu \bar C_1, \quad s_{ab} \, \phi_1  = +\, m_1 \, \bar C_1, \quad 
s_{ab} \,C_1 = - \, B, \quad s_{ab}\; \big [\bar C_1, B, F_{\mu\nu} \big ] = 0,
\]
\[
s_{b} \, A_\mu  = \partial_\mu  C_1, \quad 
s_{b} \, \phi_1  = +\, m_1 \,  C_1, \quad s_{b}\, \bar C_1 = + \, B, \quad s_{b}\; \big [C_1, B, F_{\mu\nu} \big ] = 0,
\eqno(A.9)
\]
due to which the gauge-fixing\footnote{The gauge-fixing term: $\frac{1}{2}\, B^2 - B\, [(\partial \cdot A) +  m_1 \, \phi_1]
\equiv -\, \frac{1}{2}\,[(\partial \cdot A) +  m_1 \, \phi_1]^2 $  for the Abelian 1-form field $A_\mu$ is popularly known as the gauge-fixing term in the
't Hooft gauge for our D-dimensional St{\" u}ckelberg-modified massive Abelian 1-from gauge theory (see, e.g. [31] for details).}
and FP-ghost terms can be precisely computed, namely; 
\[
{\cal L}_{(gf)}  + {\cal L}_{(FP)} = s_b \, s_{ab} \Big [\dfrac{1}{2} \, A_\mu\, A^\mu - \dfrac{1}{2}\, \phi_1^2  \Big ]
\]
\[
\equiv \dfrac{1}{2}\, B^2 - B\, \big [ (\partial \cdot A) +  m_1 \, \phi_1 \big ] - \partial_\mu \bar C_1 \, \partial^\mu C_1 + m_1^2 \, \bar C_1\, C_1,
\eqno(A.10)
\]
where $B$ is the Nakanishi-Lautrup auxiliary field and fermionic 
(i.e. $C_1^2 = 0, \bar C_1^2 = 0, C_1\, \bar C_1 + \bar C_1\,  C_1 = 0$) (anti-)ghost fields $(\bar C_1)C_1$ are invoked into our theory
to maintain the sanctity of the {\it unitarity} for our BRST-quantized version of the St{\" u}ckelberg-modified massive Abelian 1-form theory.
The {\it total} Lagrangian density [$ {\cal L}^{(1)}_{(B)} = {\cal L}_{(S)}^{(1)} + {\cal L}_{(gf)}  + {\cal L}_{(FP)}$], that respects 
the infinitesimal, continuous and off-shell nilpotent
(anti-)BRST symmetry transformations, is 
\[ 
{\cal L}^{(1)}_{(B)} = -\, \dfrac{1}{4}\, F^{\mu\nu}\, F_{\mu\nu} + \dfrac{m_1^2}{2} \, A_\mu \, A^\mu - \, m_1\, A_\mu \, \partial^\mu \phi_1
+ \dfrac{1}{2}\, \partial_\mu \phi_1 \, \partial^\mu \phi_1
\]
\[  
+\, \dfrac{1}{2}\, B^2 - B\, \Big [ (\partial \cdot A) +  m_1 \, \phi_1 \Big ]  - \partial_\mu \bar C_1 \, \partial^\mu C_1 + m_1^2 \, \bar C_1\, C_1.
\eqno(A.11)
\]
because we observe that: $s_b \,{\cal L}^{(1)}_{(B)} = - \, [B\, \partial^\mu C_1], \; s_{ab} \,{\cal L}^{(1)}_{(B)} = - \, [B\, \partial^\mu \bar C_1]$.
As a consequence, the D-dimensional 
action integral $S = \int d^D x\; {\cal L}^{(1)}_{(B)}$ remains invariant (i.e. $s_{(a)b} \, S = 0$) under the infinitesimal, continuous and 
off-shell nilpotent (anti-)BRST
symmetry transformations $s_{(a)b} $ [cf. Eq. ($A.9$)] due to the validity of Gauss's divergence theorem.

We end this Appendix with a crucial remark. The BRST-quantized [i.e. (anti-)BRST invariant] 
version of the Lagrangian density
($A.11$) takes the following form in the specific three (2 + 1)-dimensional (3D) Minkowskian flat spacetime
\[ 
{\cal L}^{(1)}_{(B)} = -\, \dfrac{1}{2}\, \Big [\varepsilon_{\mu\nu\sigma}\, \partial^\nu A^\sigma \Big ]^2 
+ \dfrac{m_1^2}{2} \, A_\mu \, A^\mu - \, m_1\, A_\mu \, \partial^\mu \phi_1
+ \dfrac{1}{2}\, \partial_\mu \phi_1 \, \partial^\mu \phi_1
\]
\[  
+\, \dfrac{1}{2}\, B^2 - B\, \big [ (\partial \cdot A) +  m_1 \, \phi_1 \big ]  - \partial_\mu \bar C_1 \, \partial^\mu C_1 + m_1^2 \, \bar C_1\, C_1,
\eqno(A.12)
\]
where the totally antisymmetric 3D Levi-Civita tensor $\varepsilon_{\mu\nu\sigma} $ has been taken into account to express the kinetic term
(i.e.  $-\,\frac{1}{4}\, F^{\mu\nu}\, F_{\mu\nu} $) for the massive Abelian 1-form gauge field $A_\mu$. There is a possibility to add the
(anti-)BRST invariant (i.e. $s_{(a)b} \widetilde \phi_2 = 0, \; s_{(a)b} \widetilde \phi_\mu = 0 $) terms like (i) 
a derivative on the pseudo-scalar field (i.e. $\widetilde \phi_2$),  and (ii) the inclusion of an axial-vector field (i.e. $\widetilde \phi_\mu$) 
with proper mass dimension (in the natural units: $\hbar = c = 1 $) as far as the generalization of the kinetic term for the 
massive Abelian 1-form gauge field is concerned. 
Thus, we note that the following generalized form of the {\it properly} gauge-fixed BRST-quantized
version of the St{\" u}ckelberg-modified Lagrangian density for the 3D massive Abelian 1-form gauge theory emerges out, namely;
\[ 
{\cal L}^{(1)}_{(B)} = -\, \dfrac{1}{2}\, \Big [\varepsilon_{\mu\nu\sigma}\, \partial^\nu A^\sigma - \dfrac{1}{2}\, \partial_\mu \widetilde \phi_2
+ m_1\, \widetilde \phi_\mu \Big ]^2 
+ \dfrac{m_1^2}{2} \, A_\mu \, A^\mu - \, m_1\, A_\mu \, \partial^\mu \phi_1
+ \dfrac{1}{2}\, \partial_\mu \phi_1 \, \partial^\mu \phi_1
\]
\[  
+ \dfrac{1}{2}\, \Big [ (\partial \cdot \widetilde \phi) + \dfrac{m_1}{2}\,\widetilde \phi_2 \Big ]^2
+\, \dfrac{1}{2}\, B^2 - B\, \big [ (\partial \cdot A) +  m_1 \, \phi_1 \big ]  - \partial_\mu \bar C_1 \, \partial^\mu C_1 + m_1^2 \, \bar C_1\, C_1,
\eqno(A.13)
\]
which will be taken into consideration in our Sec. 3. It is worthwhile to point out that (i) the kinetic term for the massive Abelian 1-form gauge field 
$A_\mu$, and (ii) the gauge-fixing term (i.e. $ +\,\frac{1}{2}  [(\partial \cdot \widetilde \phi) + \frac{1}{2}\, m_1\, \widetilde \phi_2]^2 $) for
the axial-vector field $\widetilde \phi_\mu $, can be
linearized by introducing the Nakanishi-Lautrup type auxiliary fields (${\cal B}_\mu, \; B_1 $) in the following manner:
\[ 
{\cal L}^{(1)}_{(B)} = \dfrac{1}{2}\, {\cal B}^\mu \, {\cal B}_\mu
- {\cal B}^\mu \,  \Big [\varepsilon_{\mu\nu\sigma}\, \partial^\nu A^\sigma - \dfrac{1}{2}\, \partial_\mu \widetilde \phi_2
+ m_1\, \widetilde \phi_\mu\Big ] 
+ \dfrac{m_1^2}{2} \, A_\mu \, A^\mu - \, m_1\, A_\mu \, \partial^\mu \phi_1
+ \dfrac{1}{2}\, \partial_\mu \phi_1 \, \partial^\mu \phi_1
\]
\[  
- \dfrac{1}{2}\,{\cal B}_1^2 - {\cal B}_1\, \Big [ (\partial \cdot \widetilde \phi) + \dfrac{m_1}{2}\, \widetilde \phi_2 \Big ]
+\, \dfrac{1}{2}\, B^2 - B\, \big [ (\partial \cdot A) +  m_1 \, \phi_1 \big ] - \partial_\mu \bar C_1 \, \partial^\mu C_1 + m_1^2 \, \bar C_1\, C_1.
\eqno(A.14)
\]
The above {\it most} generalized form of the 3D BRST-quantized version of the St{\" u}ckelberg-modified Lagrangian density for the 
massive Abelian 1-form gauge theory still respects the (anti-)BRST symmetry transformations ($A.9$) because all
the {\it new} fields (that have been incorporated into our theory) do {\it not} transform under the 
infinitesimal, continuous and off-shell nilpotent (anti-)BRST
symmetry transformations (i.e. $s_{(a)b} [{\cal B}_1, \; {\cal B}_\mu, \;\widetilde \phi_2, \; \widetilde \phi_\mu ] = 0$). We would like to remark that
the pseudo-scalar field ($\widetilde \phi_2$)
and the axial-vector field ($\widetilde \phi_\mu$)
have been introduced into our theory for the existence of the co-BRST symmetry transformations
in our 3D BRST-quantized version of the {\it combined} field-theoretic system of the free Abelian 1-form and 2-form gauge theories 
(cf. Secs. 4 and 5 for details).\\

\vskip 0.5 cm 
\begin{center}
{\bf Appendix B: \bf St{\" u}ckelberg-Modified Massive Abelian 2-From Gauge Theory: First-Class Constraints, Gauge and BRST Symmetries}\\
\end{center}

\vskip 0.5 cm

\noindent
We begin with the original Lagrangian density (i.e. ${\cal L}_{(0)}^{(2)} $) for the D-dimensional 
(with $\mu, \nu, \sigma...= 0, 1, 2, ...D-1$) massive Abelian 2-form 
[$B^{(2)} = \frac{1}{2!} \; B_{\mu\nu}\, (dx^\mu \wedge dx^\nu) $] theory as 
\[
{\cal L}_{(0)}^{(2)} =  \dfrac{1}{12}\, H^{\mu\nu\sigma}\, H_{\mu\nu\sigma} - \dfrac{m_2^2}{4} \, B_{\mu\nu} \, B^{\mu\nu},
\eqno(B.1)
\]
where (i) the superscript $(2)$ on the above Lagrangian density
denotes that we are dealing with the {\it massive} Abelian 2-form theory, (ii) the subscript $(0)$ stands for the
{\it original} Lagrangian density, (iii) the field-strength tensor $H_{\mu\nu\sigma} = 
\partial_\mu B_{\nu\sigma} + \partial_\nu B_{\sigma\mu} + \partial_\sigma B_{\mu\nu}$ is derived from the Ableian
3-form $H^{(3)} = d\, B^{(2)} \equiv \frac{1}{3!}\, H_{\mu\nu\sigma}\, (dx^\mu \wedge dx^\nu \wedge dx^\sigma)$ 
where $d = \partial_\mu\, (dx^\mu)$ [with $d^2 = 
\frac{1}{2!} \, (\partial_\mu \partial_\nu - \partial_\mu \partial_\nu)\, (dx^\mu \wedge dx^\nu)  = 0$] is the exterior derivative, and (iv) the 
symbol  $m_2$ stands for the {\it rest} mass of the bosonic Abelian 2-form field $B_{\mu\nu}$. The 
starting Lagrangian density ($B.1$)) does {\it not} respect the gauge transformations. We use, at this juncture,
 the following replacement for the field $B_{\mu\nu}$ due to St{\" u}ckelberg's formalism [31], namely; 
\[
B_{\mu\nu}  \to B_{\mu\nu}  - \dfrac{1}{m_2} \, \Big (\partial_\mu \phi_\nu - \partial_\nu \phi_\mu \Big ) \equiv
B_{\mu\nu}  - \dfrac{1}{m_2} \, \Phi_{\mu\nu},
\eqno(B.2)
\]
where the symbol $\Phi_{\mu\nu} = \partial_\mu \phi_\nu - \partial_\nu \phi_\mu $ 
is the field-strength tensor for the {\it newly} introduced St{\" u}ckelberg bosonic vector field $\phi_\mu$. Under the
field-replacement ($B.2$), the kinetic term of the Lagrangian density (i.e. ${\cal L}_{(0)}^{(2)} $) does {\it not} change
at all. However, the mass term changes. Thus, we obtain the St{\" u}ckelberg-modified version of the Lagrangian density (i.e. ${\cal L}_{(S)}^{(2)}$),
from the starting original  Lagrangian density (i.e. ${\cal L}_{(0)}^{(2)} $), as follows
\[
{\cal L}_{(S)}^{(2)} =  \dfrac{1}{12}\, H^{\mu\nu\sigma}\, H_{\mu\nu\sigma} - \dfrac{m_2^2}{4} \, B_{\mu\nu} \, B^{\mu\nu}
+ \dfrac{m_2}{2} \, B_{\mu\nu} \, \Phi^{\mu\nu} - \dfrac{1}{4} \, \Phi_{\mu\nu} \, \Phi^{\mu\nu},
\eqno(B.3)
\]
which respects (i.e. $\tilde \delta_g \, {\cal L}_{(S)}^{(2)} = 0$) the following infinitesimal and 
continuous local gauge symmetry transformations ($\tilde \delta_g $), namely;
\[
\tilde \delta_g \,B_{\mu\nu}  = - \big (\partial_\mu \Lambda_\nu -  \partial_\mu \Lambda_\nu \big ), \quad  \tilde \delta_g \,\phi_\mu
 = \partial_\mu \Lambda - \, m_2 \, \Lambda_\mu, \quad \tilde \delta_g \,\Phi_{\mu\nu}  
= -\, m_2\,  \big (\partial_\mu \Lambda_\nu -  \partial_\mu \Lambda_\nu \big ),
\eqno(B.4)
\]
where (i) the kinetic term for the $B_{\mu\nu}$ field remains invariant because we observe that: $\tilde \delta_g H_{\mu\nu\sigma} = 0$,
(ii) the local gauge transformation parameter $\Lambda (x)$ is a Lorentz scalar, and (iii) the Lorentz vector 
local gauge parameter $\Lambda_\mu (x)$ is {\it also} present in our theory. The above gauge transformations ($B.4$) are
generated by the first-class constraints  that  are associated with the Lagrangian density (i.e. ${\cal L}_{(S)}^{(2)} $)
which we discuss concisely in our next paragraph.

To find out the exact expressions for the first-class constraints, first of all, we define the canonical corrugate momenta
 $\Pi^{\mu\nu}_{(B)} $ and  $\Pi^{\mu}_{(\phi)} $ w.r.t.
the massive gauge field $B_{\mu\nu}$ and the St{\" u}ckelberg bosonic  vector field $\phi_\mu$. These conjugate momenta are
as follows:
\[
\Pi^{\mu\nu}_{(B)} = \frac {\partial {\cal L}^{(2)}_{(S)}}{\partial (\partial_0 B_{\mu\nu})} = \dfrac{1}{2}\,
H^{0\mu\nu}  \;\;\Longrightarrow \;\; \Pi^{0i}_{(B)}  = \dfrac{1}{2}\, H^{00i} \approx 0, \qquad
\Pi^{ij}_{(B)} =  \dfrac{1}{2}\, H^{0ij},
\] 
\[
\Pi^\mu_{(\phi)} = \frac {\partial {\cal L}^{(2)}_{(S)}}{\partial (\partial_0 \phi_\mu)} = m_2\, B^{0\mu} - \Phi^{0\mu} 
\Longrightarrow \Pi^{0}_{(\phi)}  =   m_2\, B^{00} - \Phi^{00}\approx 0, \;
\Pi^{i}_{(\phi)} =  m_2\, B^{0i} - \Phi^{0i}. 
\eqno(B.5)
\]
It is clear, from the above equation, that we have {\it two} primary constraints (i.e. $\Pi^{0i}_{(B)}  \approx 0,
\; \Pi^{0}_{(\phi)} \approx 0 $) on our theory. The requorements of the time-evotion invariance of the primary comstraints
lead to the derivation of the secondary constraints (SCs). The conventional canonical approach to derive the SCs is
the Hamiltonian formalism. However, for our simple and well-studied field-theoretic system, we can apply the 
Lagrangian formulation where the EL-EoM w.r.t the basic massive gauge field $B_{\mu\nu}$ and the St{\" u}ckelberg
bosonic field $\phi_\mu$ turn out to be quite handy. In this connection, we find the following
\[
\dfrac{1}{2}\, \partial_\mu H^{\mu\nu\sigma} = -\, \dfrac{m_2}{2} \, \Big (m_2 \, B^{\nu\sigma} - \Phi^{\nu\sigma} \Big ), 
\qquad \partial_\mu \Big (m_2 \, B^{\mu\nu} - \Phi^{\mu\nu} \Big ) = 0,
 \eqno(B.6)
\]
which have been derived from the Lagrangian density ${\cal L}_{(S)}^{(2)}$ [cf. Eq. ($B.3$)]. Taking into account (i) the choices:
$\nu = 0, \; \sigma = j $ in the {\it first} entry, and (ii) the choice: $\nu = 0 $ in the {\it second} entry, we obtain the 
following useful relationships
\[
\partial_0 \Big [\dfrac{1}{2}\,  H^{00j} \Big ] + \partial_i \Big [\dfrac{1}{2}\,  H^{i0j} \Big ]
 = -\, \dfrac{m_2}{2} \, \Big (m_2 \, B^{0j} - \Phi^{0j} \Big )  \Rightarrow \partial_0 \Pi^{0j}_{(B)} = \partial_i \Pi^{ij}_{(B)} - 
\dfrac{m_2}{2} \, \Pi^{0j}_{(\phi)} \approx 0,
 \]
 \[
 \partial_0 \Big (m_2 \, B^{00} - \Phi^{00} \Big ) + \partial_i \Big (m_2 \, B^{i0} - \Phi^{i0} \Big ) = 0 
 \;\;\Longrightarrow \;\; \partial_0 \Pi^0_{(\phi)} = \partial_i \Pi^i_{(\phi)}  \approx 0,
 \eqno(B.7)
\]
which demonstrate that we have {\it two} SCs on our 3D theory that are: $\partial_i \Pi^{ij}_{(B)} - 
\frac{m_2}{2} \, \Pi^{0j}_{(\phi)} \approx 0,\;  \partial_i \Pi^i_{(\phi)}  \approx 0$. Since all the {\it four} constraints are expressed in terms
of the components of the conjugate momenta, they commute amongst themselves as per the standard rules of the equal-time 
canonical commutation relations. Hence, these
constraints are (i) a set of first-class constraints in the language of Dirac, and (ii) these constraints are the generators for the 
local gauge symmetry transformations that have been listed in our equation ($B.4$). Since our present system is a well-studied field-theoretic model,
it has been found that there are {\it no} further constraints on our theory (by using the conventional Hamiltonian formalism). Hence, we have
only {\it two} primary and {\it two}  secondary constraints on our theory in the terminology of Dirac's prescription for the classification scheme.

The gauge-fixing and FP-ghost parts of the BRST-invariant Lagrangian density ${\cal L}_{(B, {\cal B})}^{(2)}$ has already been computed in our earlier
work (see, e.g. [23] for details). The precise expression for {\it this} 
total  D-dimensional BRST-invariant Lagrangian density is as follows
\[
{\cal L}_{(B, {\cal B})}^{(2)} =  \dfrac{1}{12}\, H^{\mu\nu\sigma}\, H_{\mu\nu\sigma} - \dfrac{m_2^2}{4} \, B_{\mu\nu} \, B^{\mu\nu}
+ \dfrac{m_2}{2} \, B_{\mu\nu} \, \Phi^{\mu\nu} - \dfrac{1}{4} \, \Phi_{\mu\nu} \, \Phi^{\mu\nu},
\]
\[
+ B^{\mu}\left( \partial^\nu B_{\nu\mu} - \frac{1}{2}\, \partial_\mu \phi_2 + m_2 \phi_\mu \right) 
- \frac{1}{2}\,B^\mu B_\mu  
+ \frac{1}{2}\, B_1^2 + B_1 \, \Big [(\partial \cdot \phi) + \frac{m_2}{2} \,\phi_2 \Big ] 
\]
\[ 
+  \big(\partial_\mu \bar C_2 - m_2 \,\bar C_\mu \big) \big(\partial^\mu C_2 - m_2\, C^\mu \big) + \frac{1}{2}\, m_2^2\, \bar \beta \beta 
- \big(\partial_\mu \bar C_\nu - \partial_\nu \bar C_\mu \big) \big(\partial^\mu C^\nu \big) 
\]
\[
- \frac{1}{2}\,\partial_\mu \bar \beta \,\partial^\mu \beta  
- \frac{1}{2} \, \Big [(\partial \cdot\bar C) +  m_2 \, \bar C_2 + \frac{\rho}{4} \Big ]\, \lambda 
- \frac{1}{2} \, \Big [(\partial \cdot C) +  m_2 \, C_2 - \frac{\lambda}{4} \Big ] \,\rho,
\eqno(B.8)
\]
where $(\bar C_\mu) C_\mu$ and $(\bar C_2)C_2$ are the fermionic ($\bar C^2_\mu = 0$, $C^2_\mu = 0$, $C_\mu C_\nu + C_\nu C_\mu = 0$, 
$\bar C_\mu \bar C_\nu + \bar C_\nu \bar C_\mu = 0$, $\bar C_\mu C_\nu + C_\nu \bar C_\mu = 0$, $C_2^2 = 0$, $\bar C_2^2 = 0$, 
$C_2 \,\bar C_2 + \bar C_2 \,C_2 = 0$, etc.)  Lorentz vector and scalar
(anti-)ghost fields, respectively, which are endowed with the ghost numbers $(-1)+1$, 
the bosonic (i.e. $\beta^2 \neq 0, \; \bar \beta^2 \neq 0, \; \beta\, \bar \beta = \bar \beta\, \beta  $)
(anti-)ghost fields $(\bar \beta) \beta$ carry the ghost number equal to $(-2) +2$,  the auxiliary 
(anti-)ghost fields 
$(\rho) \lambda$ [with their explicit expressions: $\rho = -\, (\partial \cdot \bar C)$ and $\lambda = +\, (\partial \cdot C)$] carry the
ghost numbers $(- 1) +1$, respectively. 
The infinitesimal and continuous local gauge symmetry transformations ($B.4$) can be generalized to their counterparts  infinitesimal, continuous and 
off-shell nilpotent (i.e. $s_b^2 = 0$) BRST symmetry transformations $s_b$ as (see, e.g. [23] for details) 
\[
s_b B_{\mu\nu} = - (\partial_\mu C_\nu - \partial_\nu C_\mu), \qquad 
s_b C_\mu  = - \partial_\mu \beta, \qquad  s_b \bar C_\mu = B_\mu, \qquad s_b \bar \beta = -\, \rho, 
\]
\[
s_b \phi_\mu = \partial_\mu C_2 - m_2\, C_\mu, \quad  
s_b C_2 = - \,m_2\,\beta, \quad s_b \Phi_{\mu\nu} = -\, m_2\, (\partial_\mu C_\nu - \partial_\nu C_\mu),
\]
\[ s_b \bar C_2 =  B_1, \qquad s_b \phi_2 = \lambda, 
\qquad 
s_b [\rho, \,\lambda, \, \beta,  \, B_1, \, B_\mu,\, H_{\mu\nu\sigma}] = 0.
 \eqno(B.9)
\]
Under the above infinitesimal, continuous and nilpotent transformations, the 
D-dimensional Lagrangian density ${\cal L}_{(B, {\cal B})}^{(2)}$ transforms to the total spacetime derivative as follows
\[
s_b {\cal L}_{(B, {\cal B})} = - \partial_\mu \bigg[
 \big(\partial^\mu C^\nu - \partial^\nu C^\mu  \big)\, B_\nu + \frac{1}{2}\,  \lambda\, B^\mu 
- \big(\partial^\mu C_2 - m_2 \,C^\mu\big)\, B_1 - \frac{1}{2}\, \rho \, \partial^\mu \beta \bigg],
 \eqno(B.10)
\]
which renders the action integral $S = \int d^D x\, {\cal L}_{(B, {\cal B})}$ invariant because of the validity of the Gauss divergence theorem
due to which all the physical fields vanish off as $x \to \pm\, \infty$.

In the specific three (2 + 1)-dimensional flat Minkowskian spacetime, the kinetic term (i.e. $\frac{1}{12}\, H^{\mu\nu\sigma}\, H_{\mu\nu\sigma}$)
can be expressed in terms of the 3D Levi-Civita tensor because we observe that: $\frac{1}{12}\, H^{\mu\nu\sigma}\, H_{\mu\nu\sigma}
= \frac{1}{2} \, (H_{012})^2 \equiv \frac{1}{2} \, [\frac{1}{2}\, \varepsilon^{\mu\nu\sigma}\, \partial_\mu B_{\nu\sigma} ]^2$. To be precise, we note
that, only a {\it single} component (i.e. $H_{012}$) of the totally antisymmetric field-strength tensor $H_{\mu\nu\sigma}$, exists in 3D which can be
expressed in terms of the 3D Levi-Civita tensor and a derivative on the field $B_{\mu\nu}$. It is very interesting to point out that 
this kinetic term for the massive gauge field $B_{\mu\nu}$ can be generalized by incorporating a pseudo-scalar field (i.e. $\widetilde \phi_1 $)
with proper mass dimension (in the natural units: $\hbar = c = 1 $). In other words, we have 
\[
\dfrac{1}{2} \, \Big [\dfrac{1}{2} \, \varepsilon^{\mu\nu\sigma}\, \partial_\mu B_{\nu\sigma} \Big ]^2 \Rightarrow 
\dfrac{1}{2} \,\Big  [\dfrac{1}{2} \,\varepsilon^{\mu\nu\sigma}\, \partial_\mu B_{\nu\sigma} + m_2 \, \widetilde \phi_1 \Big ]^2 \equiv
{\cal B} \,\Big(\dfrac{1}{2}\,\varepsilon^{\mu\nu\sigma} \,\partial_\mu B_{\nu\sigma} + m_2\, \widetilde \phi_1 \Big) - \dfrac{{\cal B}^2} {2},
 \eqno(B.11)
\]
where the pseudo-scalar field ${\cal B}$ is the  Nakanishi-Lautrup type auxiliary field which  has been invoked to linearize the 
{\it general} form of the kinetic term (i.e. $\frac{1}{2} \, [\frac{1}{2} \,\varepsilon^{\mu\nu\sigma}\, \partial_\mu B_{\nu\sigma}  
+ m_2\, \widetilde \phi_1]^2 $) 
for the massive 2-form gauge field $B_{\mu\nu}$. Thus, ultimately, we have the following explicit form of the BRST-invariant Lagrangian
density (i.e. ${\cal L}^{(3D)}_{(B, {\cal B})} $) for the {\it massive} Abelian 2-form gauge theory
in the three (2 + 1)-dimensional (3D) Minkowskian flat speacetime, namely;
\[
{\cal L}^{(3D)}_{(B, {\cal B})} =  {\cal B} \,\Big(\dfrac{1}{2}\,\varepsilon^{\mu\nu\sigma} \,\partial_\mu B_{\nu\sigma} + m_2\, \widetilde \phi_1 \Big) 
- \dfrac{{\cal B}^2} {2} - \dfrac{m_2^2}{4} \, B_{\mu\nu} \, B^{\mu\nu}
+ \dfrac{m_2}{2} \, B_{\mu\nu} \, \Phi^{\mu\nu} - \dfrac{1}{4} \, \Phi_{\mu\nu} \, \Phi^{\mu\nu},
\]
\[
+ B^{\mu}\left( \partial^\nu B_{\nu\mu} - \frac{1}{2}\, \partial_\mu \phi_2 + m_2 \,\phi_\mu \right) 
- \dfrac{1}{2}\,B^\mu B_\mu  
+ \dfrac{1}{2}\, B_1^2 + B_1 \Big [(\partial \cdot \phi) + \frac{m_2}{2} \,\phi_2 \Big ] 
\]
\[ 
+  \big(\partial_\mu \bar C_2 - m_2 \,\bar C_\mu \big) \big(\partial^\mu C_2 - m_2\, C^\mu \big) + \dfrac{1}{2}\, m_2^2\, \bar \beta \beta 
- \big(\partial_\mu \bar C_\nu - \partial_\nu \bar C_\mu \big) \big(\partial^\mu C^\nu \big) 
\]
\[
- \dfrac{1}{2}\,\partial_\mu \bar \beta \,\partial^\mu \beta  
- \dfrac{1}{2} \, \Big [(\partial \cdot\bar C) +  m_2 \, \bar C_2 + \dfrac{\rho}{4} \Big ]\, \lambda 
- \dfrac{1}{2} \, \Big [(\partial \cdot C) +  m_2 \, C_2 - \dfrac{\lambda}{4} \Big ] \,\rho,
\eqno(B.12)
\]
which {\it still} respects the infinitesimal, continuous and off-shell nilpotent (i.e. $s_b^2 = 0 $) BRST symmetry transformations
that have been listed in equation ($B.9$) provided we take into account the BRST invariance (i.e. $s_b \widetilde \phi_1 = 0, \;
s_b {\cal B} = 0$)
of (i) the pseudo-scalar field (i.e. $\widetilde \phi_1 $), and (ii) the pseudo-scalar 
  Nakanishi-Lautrup type auxiliary field ${\cal B}$. We would like to add that the gauge-fixing term
for the D-dimensional Abelian 2-form field: $B^{\mu}\left( \partial^\nu B_{\nu\mu} 
- \frac{1}{2}\, \partial_\mu \phi_2 + m_2 \,\phi_\mu \right) 
- \frac{1}{2}\,B^\mu B_\mu  = +\, \frac{1}{2}\,[ \partial^\nu B_{\nu\mu} 
- \frac{1}{2}\, \partial_\mu \phi_2 + m_2 \,\phi_\mu ]^2$ is the analogue of the gauge-fixing term in the 
't Hooft gauge for the St{\" u}ckelberg-modified  massive 
Abelian 1-form gauge field $A_\mu$ which we have discussed in our Appendix A. The above expression for Lagrangian
density (i.e. ${\cal L}^{(3D)}_{(B, {\cal B})} $) will be taken into consideration in our Sec. 3 along with the
{\it final} form of the BRST-invariant Lagrangian density for the St{\" u}ckelberg-modified massive Abelian 1-form gauge
theory in the specific 3D spacetime (cf. Appendix A).\\

\vskip 0.5 cm 
\begin{center}
{\bf Appendix C: \bf Scalar and Pseudo-scalar Fields of 3D BRST-Quantized Theory}\\
\end{center}

\vskip 0.5 cm

\noindent
The central theme of our present Appendix is  {\it two} folds. First of all, we show that both the pairs of scalar and pseudo-scalar fields
(i.e. $\phi_{(1, 2)} $ and $\widetilde \phi_{(1, 2)}$) obey the Klein-Gordon EL-EoM (i.e. $[\Box + m^2] \, \phi_{(1, 2)} = 0$, \, 
$[\Box + m^2] \,\widetilde  \phi_{(1, 2)} = 0$)
implying that {\it both} the pairs correspond to the relativistic elementary particles with the rest mass equal to $m$. Second, we explicitly 
demonstrate that there is a relative sign {\it difference} in the kinetic terms for both the pairs of the scalar
and pseudo-scalar fields  (i.e. $\phi_{(1, 2)} $ and $\widetilde \phi_{(1, 2)}$). Toward our {\it first} goal in mind, we note that the 
scalar field $\phi_1 $ and  pseudo-scalar $\widetilde \phi_1$ obey the following EL-EoM from the non-ghost part (i.e. ${\cal L}_{(B, {\cal B})}^{(NG)} $) 
of the Lagrangian density [cf. Eq. (12)], namely;
\[
\Box \,\phi_1 - m \, (\partial \cdot A) = - \,m\; B, \qquad  -\,  \Box \,\widetilde \phi_1  = m\; {\cal B} 
- \dfrac{m}{2}\, \big (\varepsilon^{\mu\nu\sigma}\, \partial_\mu B_{\nu\sigma}\big ).
\eqno(C.1)
\]
It is straightforward, at this stage, to note that the substitutions of the following
\[
B = (\partial \cdot A) + m\, \phi_1, \qquad  {\cal B} =  
 \dfrac{1}{2} \, \big (\varepsilon^{\mu\nu\sigma}\, \partial_\mu B_{\nu\sigma}\big ) + m\, \widetilde \phi_1,
\eqno(C.2)
\]
into our equation $(C.1)$, leads  to the derivations of the well-known Klein-Gordon EL-EoM: $[\Box + m^2] \, \phi_{1} = 0$, \,
$[\Box + m^2]\, \widetilde  \phi_{1} = 0$. Thus, we observe that the (pseudo-)scalar fields $(\widetilde \phi_1)\phi_1$ correspond to the
relativistic particles with the {\it equal} rest mass $m$. In exactly similar manner, we obtain the EL-EoM for the 
(pseudo-)scalar fields $(\widetilde \phi_2)\phi_2$ as follows:
\[
 \partial_\mu {\cal B}^\mu = -\, m\; {\cal B}_1, \qquad -\, (\partial_\mu B^\mu) = + \,m\; B_1.
\eqno(C.3)
\]
The above EL-EoM lead to the derivations of  the well-known relativistic Klein-Gordon (KG) EL-EoM: 
$[\Box + m^2]\, \widetilde  \phi_{2} = 0, \;[\Box + m^2] \, \phi_{2} = 0$ provided we 
substitute the following EL-EoMs w.r.t. the Nakanishi-Lautrup auxiliary fields, namely;
\[
{\cal B}_\mu  = \varepsilon_{\mu\nu\sigma} \, \partial^\nu A^\sigma - \dfrac{1}{2}\, \partial_\mu \widetilde \phi_2 
+\, m\, \widetilde \phi_\mu, \quad{\cal  B}_1 = -\, \big [(\partial \cdot \widetilde \phi) + \dfrac{m}{2}\, \widetilde \phi_2 \big ],
\] 
\[
B_\mu  = (\partial^\nu B_{\nu\mu}) - \dfrac{1}{2}\, \partial_\mu \phi_2 +\, m\, \phi_\mu, \quad B_1 = -\, \big [(\partial \cdot \phi) + \dfrac{m}{2}\, \phi_2 \big ],
\eqno(C.4)
\]
into the EL-EoM $(C.3)$ which have been derived from the  non-ghost part (i.e. ${\cal L}_{(B, {\cal B})}^{(NG)} $) 
of the 
Lagrangian density [cf. Eq. (12)] of our 3D BRST-quantized theory.

Now we dwell a bit on the kinetic terms for the (pseudo-)scalar fields $(\widetilde \phi_1)\phi_1$ and $(\widetilde \phi_2)\phi_2$. respectively,  which
satisfy the relativistic KG equation of motion (i.e. $[\Box + m^2] \, \phi_{(1, 2)} = 0, \,
[\Box + m^2]\, \widetilde  \phi_{(1, 2)} = 0$). In this context, we focus, once again, 
on the non-ghost part (i.e. ${\cal L}_{(B, {\cal B})}^{(NG)}$)
that is listed in equation (12). First of all,  we note that the kinetic term (i.e. $\frac{1}{2}\, \partial_\mu \phi_1\, \partial^\mu \phi_1 $)
for the scalar field $\phi_1$ is {\it positive}. On the other hand, we find that the pseudo-scalar field $\widetilde \phi_1$
is endowed with the {\it negative} kinetic term (i.e. $ -\, \frac{1}{2}\, \partial_\mu \widetilde  \phi_{1}\, 
\partial^\mu \widetilde  \phi_{1} $). Thus, the 
pseudo-scalar field $\widetilde \phi_1$ (i) carrying the negative kinetic term, and (ii) satisfying the normal relativistic KG  equation
of motion,  belongs to the category of the ``exotic'' fields which have been called as the `phantom'' fields in the realm of the cyclic,
bouncing and self-accelerated cosmological models of the Universe (see, e.g. [33-38]). In exactly similar fashion, if we
use the expression for ${\cal B}_\mu$ from equation $(C.4)$, the first {\it two} terms of the  
non-ghost part (i.e. ${\cal L}_{(B, {\cal B})}^{(NG)}$) of the Lagrangian density [cf. Eq. (12)] become the following, namely;
\[
\dfrac{1}{2}\, {\cal B}^\mu\, {\cal B}_\mu - {\cal B}^\mu\, {\cal B}_\mu = -\, \dfrac{1}{2}\, {\cal B}^\mu\, {\cal B}_\mu
\equiv -\, \dfrac{1}{2}\, \Big [\varepsilon_{\mu\nu\sigma} \, \partial^\nu A^\sigma - \dfrac{1}{2}\, \partial_\mu 
\widetilde \phi_2 + m\, \widetilde \phi_\mu \Big ]^2,
\eqno(C.5)
\]
which establishes that the kinetic term (i.e. $-\,\frac{1}{8}\, \partial_\mu \widetilde \phi_2\, \partial^\mu \widetilde \phi_2 $)
for the pseudo-scalar field $\widetilde \phi_2$ is {\it negative}. On the other hand, the substitution of the 
explicit expression for the Nakanishi-Lautrup auxiliary field $B_\mu $ [cf. Eq. $(C.4)$] in the following {\it two} terms of the  
non-ghost part (i.e. ${\cal L}_{(B, {\cal B})}^{(NG)}$) of the Lagrangian density [cf. Eq. (12)], leads to:
\[
B^\mu \Big( \partial^\nu B_{\nu\mu} - \dfrac{1}{2}\, \partial_\mu \phi_2 + m\, \phi_\mu \Big) - \dfrac{1}{2}\, B^\mu B_\mu 
=  +\, \dfrac{1}{2}\, B^\mu B_\mu
\equiv
+\, \dfrac{1}{2}\, \Big [\partial^\nu B_{\nu\mu} - \dfrac{1}{2}\, \partial_\mu \phi_2 + m\, \phi_\mu \Big ]^2.
\eqno(C.6)
\]
It is crystal clear, from the above relationship, that  the scalar field $\phi_2$ is endowed with the {\it positive} kinetic term
(i.e. $\frac{1}{8}\, \partial_\mu \phi_2\, \partial^\mu \phi_2 $). It is worthwhile to mention that the two terms, on the extreme l.h.s. 
of the above equation $(C.6)$, are nothing but the eighth and ninth terms of the non-ghost part (i.e. ${\cal L}_{(B, {\cal B})}^{(NG)}$) of 
the Lagrangian density [cf. Eq. (12)].

We conclude this short (but quite useful) Appendix with a couple of crucial remarks. First of all, we note that the pseudo-scalar fields 
$\widetilde \phi_{(1, 2)} $ are endowed with the negative kinetic terms. However, both of them satisfy the relativistic KG equation of motion
implying that both of them carry the {\it equal} rest mass $m$. Thus, both of them correspond to (i) a {\it single} candidate for the
phantom field (see, e.g. [22,23,50,51] for more discussions)  and (ii) they are 
the {\it same} relativistic elementary particle representing a possible candidate for dark matter (see, e.g. [39,40,50,51]).
Second, such kinds of ``exotic'' fields/particles have become quite popular, as pointed out earlier, in a specific set of cosmological models of
the Universe (see, e.g. [33-38]) where they have been called as the ``phantom'' fields
and/or ``ghost'' fields. We would like to add that such kinds of fields/particles, 
with the well-defined rest masses, {\it also} correspond to one of the possible candidates for dark matter [39,40]. \\


\begin{thebibliography}{99}
\bibitem{RPM1}    M. B. Green, J. H. Schwarz, E. Witten, Superstring Theory, vols. 1, 2 \\(Cambridge University Press, Cambridge, 1987) 
\bibitem{RPM2}    J. Polchinski, String Theory, vols. 1, 2 (Cambridge University Press, Cambridge, 1998)    
\bibitem{RPM3}    D. Lust, S. Theisen, Lectures on String Theory (Springer-Verlag, New York, 1989)    
\bibitem{RPM4}    K. Becker, M. Becker, J. H. Schwarz, String Theory and M-Theory \\(Cambridge University Press, Cambridge, 2007)   
\bibitem{RPM5}    D. Rickles, A Brief History of String Theory From Dual Models to M-Theory \\(Springer, Germany, 2014)
\bibitem{Hari6}   Eric D'Hoker, D. H. Phong, {\it Lectures on Supersymmetric Yang-Mills Theory and Integrable Systems}, 
                  Theoretical physics at the end of the twentieth century\\  (Proceedings,  1-125, Canada, 1999)
\bibitem{Hari7}   Lars Brink, John H. Schwarz, J. Scherk, Supersymmetric Yang-Mills theories. \\Nucl. Phys. B 121, 77 (1977)
\bibitem{RPM8}    E. Witten, Topological quantum field theory. Commun. Math. Phys. 117, 353 (1988)    
\bibitem{RPM9}    A. S. Schwarz, On quantum fluctuations of instantons. Lett. Math. Phys. 2, 217 (1978)
\bibitem{RPM10}   D. Birmingham, Matthias Blau, Mark Rakowski, George Thompson, Topological field theory. Phys. Rep. 209, 129 (1991)
\bibitem{RPM11}   R. P. Malik, New topological field theories in two dimensions. \\J. Phys. A: Math. Gen. 34, 4167 (2001)
\bibitem{Hari12}  M. A. Vasiliev, Higher spin gauge theories in any dimension. \\Comptes Rendus Physique 5, 1101 (2004)
\bibitem{Hari13}  C. Sleight, M. Taronna, Higher-spin gauge theories and bulk locality.\\ Phys. Rev. Lett. 121, 171604 (2018)
\bibitem{Hari14}  C. Becchi, A. Rouet, R. Stora, The Abelian Higgs-Kibble model: unitarity of the S-operator. Phys. Lett. B 52, 344 (1974)
\bibitem{SKP15}   C. Becchi, A. Rouet, R. Stora, Renormalization of the Abelian Higgs-Kibble model. Comm. Math. Phys. 42, 127 (1975)
\bibitem{SKP16}   C. Becchi, A. Rouet, R. Stora, Renormalization of gauge theories. \\ Ann. Phys. (N. Y.) 98, 287 (1976)
\bibitem{SKP17}   I. V. Tyutin, Gauge invariance in field theory and statistical physics in operator formalism, in Lebedev Institute Preprint, 
                  Report Number: FIAN-39 (1975) (unpublished), arXiv: 0812.0580 [hep-th]
\bibitem{SKP18}   T. Eguchi, P. B. Gilkey, A. Hanson, Gravitation, gauge theories and differential geometry. Phys. Rep. 66, 213 (1980)
\bibitem{SKP19}   S. Mukhi, N. Mukunda, Introduction to Topology Differential Geometry and Group Theory for Physicists 
                  (Wiley Eastern Private Limited, New Delhi, 1990)
\bibitem{SKP20}   M. G{\" o}ckeler, T. Sch{\" u}cker, Differential Geometry, Gauge Theories and Gravity\\ (Cambridge University Press, Cambridge, 1987)
\bibitem{SKP21}   J. W. van Holten, The BRST complex and the cohomology of compact Lie algebras.
                  Phys. Rev. Lett. 64, 2863 (1990) 
\bibitem{SKP22}   B. Chauhan, S. Kumar, A. Tripathi, R. P. Malik, Modified 2D Proca theory: revisited under BRST and (anti-)chiral superfield formalisms. 
                  \\Adv. High Energy Phys. 2020, 3495168 (2020)
\bibitem{Hari23}  S. Krishna, R. Kumar, R. P. Malik, A massive field-theoretic model for Hodge theory. Ann. Phys. 414, 168087 (2020)               
\bibitem{Hari24}  R. Kumar, S. Krishna, A. Shukla, R. P. Malik, Abelian $p$-form ($p = 1, 2, 3$) gauge theories as the field theoretic models for the Hodge theory.\\
                  Int. J. Mod. Phys. A 29, 1450135 (2014) 
\bibitem{Hari25}  S. Gupta, R. P. Malik, Rigid rotor as a toy model for Hodge theory.\\ Euro. Phys. J. C 68, 325 (2010)
\bibitem{Hari26}  S. Krishna, R. P. Malik, A quantum mechanical example for Hodge theory. \\ Ann. Phys. 464, 169657 (2024)
\bibitem{HARI27}  A. K. Rao, R. P. Malik,  A 3D field-theoretic example for Hodge theory. \\Euro. Phys. Lett. (EPL)  147, 32001 (2024) 
\bibitem{HARI28}  R. Bhagya, H. Sreekumar,  E. Harikumar, R. P. Malik, Constraints, conserved charges and extended BRST algebra for a 3D 
                  field-theoretic example for Hodge theory.\\ Nucl. Phys. B 1009, 116736 (2024)
\bibitem{Ravi29}  R. Kumar, R. P. Malik, A 3D field-theoretic model: discrete duality symmetry. \\Ann. Phys. 481,  170188  (2025)               
\bibitem{Ravi30}  R. Kumar, R. P. Malik, {\it Discrete and Continuous Symmetry Transformation Operators and Their 
                  Algebraic Structures: A 3D Field-Theoretic System}, \\ arXiv: 2412.10852 [hep-th]
\bibitem{RPM31}   H. Ruegg, M. Ruiz-Altab, The St{\" u}ckelberg field. \\Int. J. Mod. Phys. A 19, 3265 (2004)   
\bibitem{des32}   S. Deser, A. Gomberoff, M. Henneaux, C. Teitelboim, Duality, self-duality, sources and charge quantization in Abelian N-form theories.
                  Phys. Lett. B 400, 80 (1997)                
\bibitem{RPM33}   P. J. Steinhardt, N. Turok, A cyclic model of the universe. Science 296, 1436 (2002)
\bibitem{RPM34}   Y. F. Cai, A. Marcian, D.-G. Wang, E. Wilson-Ewing, Bouncing cosmologies with dark matter and dark energy. Universe 3, 1 (2017)
\bibitem{RPM35}   K. Koyama, Ghost in self-accelerating universe. Class. Quant. Grav. 24, R231 (2007)
\bibitem{rpm36}   M. Novello, S.E.P. Bergliaffa, Bouncing cosmologies. Phys. Rep. 463, 127 (2008) 
\bibitem{rpm37}   J. L. Lehners, Ekpyrotic and cyclic cosmology. Phys. Rep. 465, 223 (2008) 
\bibitem{rpm38}   S. Alexander, S. Cormack, M. Gleiser, A cyclic universe approach to fine tuning.\\ Phys. Lett. B 757, 147 (2016)
\bibitem{rpm39}   V. M. Zhuravlev, D. A. Kornilov, E. P. Savelova, The scalar fields with negative kinetic energy, dark matter and dark energy.
                  Gen. Relat. Gravity 36, 1736 (2004) 
\bibitem{Hari40}  Y. Aharonov, S. Popescu, D. Rohrlich, L. Vaidman, Measurements, errors, and negative kinetic energy. Phys. Rev. A 48, 4084 (1993)
\bibitem{Hari41}  R. P. Malik, Nilpotency property, physicality criteria, constraints and standard BRST algebra: a 4D field-theoretic system.
                  Nucl. Phys. B 1022, 117230 (2026) 
\bibitem{Hari42}  P. A. M. Dirac, Lectures on Quantum Mechanics (Belfer Graduate School of Science). (Yeshiva University Press, New York, 1964)
\bibitem{Hari43}  K. Sundermeyer, Constraint Dynamics, Lecture Notes in Physics, vol. 169, \\(Springer-Verlag, Berlin, 1982)
\bibitem{SKP44}   E. C. G. Sudarshan, N. Mukunda, Classical Dynamics: A Modern Perspective \\(Wiley, New York, 1972)
\bibitem{SKP45}   D. M. Gitman, I. V. Tyutin, Quantization of Fields with Constraints \\(Springer-Verlag, Berlin, Heidelberg, 1990)
\bibitem{RPM46}   M. Henneaux, C. Teitelboim, Quantization of Gauge Systems \\(Princeton University, New Jersey, 1992)
\bibitem{SKP47}   S. Weinberg, The Quantum Theory of Fields: Modern Applications, vol. 2 (Cambridge University Press, Cambridge, 1996)
\bibitem{SKP48}   P. Mitra, R. Rajaraman, Gauge-invariant reformulation of theories with second-class constraints. Ann. Phys. 203, 157 (1990)
\bibitem{skp49}   H. J. Rothe. K. D. Rothe, Classical and Quantum Dynamics of Constrained Hamiltonian Systems, World Scientific 
                  Lecture Notes in Physics, vol. 81 \\ (World Scientific, Singapore, 2010)
\bibitem{skp50}   E. Harikumar, R. P. Malik, Pseudo-scalar field as a possible candidate for phantom field.
                  Adv. in High Energy Phys. 2025, 6687988 (2025)  
\bibitem{skp51}   S. K. Panja, E. Harikumar, R. P. Malik, Modified 3D massive Abelian 2-from theory with a single pseudo-scalar field as 
                  a phantom field: BRST approach. Adv. in High Energy Phys. 2025, 7924160 (2025)





\end{thebibliography}
\end{document}